\documentclass[twocolumn,numberedappendix,iop]{openjournal}

\usepackage[T1]{fontenc}

\DeclareRobustCommand{\VAN}[3]{#2}
\let\VANthebibliography\thebibliography
\def\thebibliography{\DeclareRobustCommand{\VAN}[3]{##3}\VANthebibliography}

\usepackage{graphicx}	%
\usepackage{amsmath}	%
\usepackage{booktabs}
\usepackage{enumitem}
\usepackage{xcolor}
\usepackage{hyperref}
\definecolor{linkcolor}{rgb}{0.0,0.3,0.5}
\hypersetup{colorlinks=true,linkcolor=linkcolor,citecolor=linkcolor,filecolor=linkcolor,urlcolor=linkcolor}
\usepackage{tikz}
\usetikzlibrary{positioning,arrows.meta,calc}
\definecolor{cdata}{HTML}{4477AA}
\definecolor{cprop}{HTML}{EE7733}
\definecolor{cscore}{HTML}{228833}
\definecolor{cfinal}{HTML}{332288}
\newcommand{\ttl}[1]{{\fontsize{8pt}{9.6pt}\selectfont\hyphenpenalty=10000 #1\par}}
\newcommand{\dtl}[1]{\vspace{2pt}{\fontsize{6.6pt}{8pt}\selectfont\hyphenpenalty=10000 #1\par}}

\newcommand{\sigln}{\sigma_{\ln}}

\newcommand{\Mhse}{M_{\mathrm{HSE}}}
\newcommand{\Mgas}{M_{\mathrm{gas}}}

\newcommand{\Ysz}{Y_{\rm SZ}}

\graphicspath{{./}{chase_figs/}}

\begin{document}

\title[Gas concentration and cluster mass proxies]{Gas concentration reduces scatter in Sunyaev--Zel'dovich and gas-mass proxies for galaxy cluster masses in MillenniumTNG}

\author{Chase Enlowsmith}
\affiliation{Department of Physics, The University of Texas at Austin, Austin, TX 78712, USA}
\email{cenlowsmith@utexas.edu}
\author{Digvijay Wadekar}
\affiliation{Department of Physics, The University of Texas at Austin, Austin, TX 78712, USA}
\author{Tibor Rothschild}
\affiliation{Department of Physics, Yale University, New Haven, CT 06520, USA}
\author{Leander Thiele}
\affiliation{Center for Data-Driven Discovery, Kavli IPMU (WPI), UTIAS, The University of Tokyo, Kashiwa, Chiba 277-8583, Japan}
\author{Daisuke Nagai}
\affiliation{Department of Physics, Yale University, New Haven, CT 06520, USA}

\begin{abstract}
Cluster abundance cosmology requires precise masses from observable proxies. Using 3430 halos with $M_{200c} > 10^{14}\,h^{-1}\,\mathrm{M}_\odot$ at $z = 0$ and $0.5$ in the MillenniumTNG simulation, we search for compact analytic corrections to the integrated Sunyaev--Zel'dovich ($Y_{\rm SZ}$--$M$) and ionized gas mass ($M_{\rm gas}$--$M$) relations. A random-forest regressor, symbolic regression and a large language model agent all identify the gas concentration, $c_{\rm gas} \equiv M_{\rm gas}(<R/2)/M_{\rm gas}(<R)$, as the most informative structural observable, where $R$ is an aperture radius estimated from the observables rather than the true $R_{200c}$. Correcting $Y_{\rm SZ}$ as $M \propto E(z)^{-2/5} Y_{\rm SZ}^{\alpha} \exp(C\,c_{\rm gas})$, with $E(z)$ the normalized Hubble rate and fitted constants $\alpha$ and $C$, reduces the scatter in $\ln M$ from 0.076 to 0.056, a 26\% reduction (31\% at $z=0$ and 17\% at $z=0.5$), recovering the $c_{\rm gas}$ dependence found by Wadekar et al. (2023) in their smaller sample; the analogous SZ pressure concentration $c_Y$ reduces it to 0.060 using SZ data alone. For $M_{\rm gas}$, the gas concentration and the stellar-to-gas mass ratio reduce the scatter from 0.073 to 0.067 and 0.053, respectively. Hydrostatic masses from the same profiles scatter more (0.19), and a constant bias correction leaves them increasingly biased low at higher mass. The $c_{\rm gas}$-corrected $Y_{\rm SZ}$ proxy is a natural target for validation with resolved SZ and X-ray follow-up, such as NIKA2 and MUSTANG-2.
\end{abstract}


\maketitle

\section{Introduction}

Galaxy cluster abundance can be measured by comparing observed halo populations with those predicted by the halo mass function \citep{ParamsFromClusters,Tinker2008,Pratt19}. This abundance is a steep function of mass and redshift, so any intrinsic scatter at fixed observable can push one of the numerous lower-mass systems into high-observable bins, biasing the mean mass at fixed observable. Current and upcoming samples make this calibration increasingly important. The sixth data release (DR6) of the Atacama Cosmology Telescope (ACT) contains 10,040 confirmed clusters selected through the thermal Sunyaev--Zel'dovich (SZ) effect, and recent South Pole Telescope (SPT) and eROSITA abundance analyses use 1005 and 5259 systems \citep{ACTDR6Clusters,Bocquet2024SPT,Ghirardini2024Cosmology}. The Simons Observatory (SO) began its survey in 2025 and forecasts 33,000 SZ-selected clusters by its end in 2034, about 200 of them at $z>2$ \citep{SO2025}.

These surveys calibrate their mass scales statistically, with galaxy weak lensing at $z\lesssim1$ and, for SO, with its own cosmic microwave background lensing at higher redshift \citep{DES2020Clusters,Bocquet2024SPT,Ghirardini2024Cosmology,SO2025}. Lensing calibrates the mean relation, so for samples of this size the scatter at fixed mass remains the limit on individual masses and must be modelled to correct the bias described above. Individual mass estimates, such as those of ACT DR5 and Planck, predict mass from the observables, using SZ relations calibrated on hydrostatic X-ray masses \citep{Hilton2021ACT,Planck2016PSZ2}; we work in this inverse direction (Section~\ref{sec:bias}).

Deeper observations support several established mass estimators. One is $Y_X=M_{\rm gas}T_X$, the product of spectroscopic X-ray temperature and gas mass, motivated as a low-scatter thermal-energy proxy \citep{Kravtsov06,Arnaud2007}. The Chandra Cluster Cosmology Project follows $Y_X$-derived mass calibration in its evolving mass-function analysis \citep{Vikhlinin2009II,Vikhlinin09}. A second approach uses resolved pressure and density profiles to reconstruct hydrostatic mass, $M_{\rm HSE}$, and is the standard individual-cluster estimate from deep follow-up. $M_{\rm HSE}$ provides mass profiles and a reference for scaling-relation calibration, as in X-COP and NIKA2 \citep{Ettori2019XCOP,MoyerAnin2024}.  

Within this broader landscape, we focus on compact estimators based on the integrated SZ signal and gas mass, which probe complementary aspects of the intracluster medium. The integrated SZ signal measures the thermal pressure of the intracluster electrons and hence the thermal energy of the intracluster medium \citep{CarlstromSZ,MroczkowskiSZ}. For a spherical integral within a fixed overdensity radius, self-similarity predicts $Y_{\rm SZ}\propto E(z)^{2/3}M^{5/3}$, which motivates $M\propto E(z)^{-2/5}Y_{\rm SZ}^{3/5}$ \citep{Nagai06}. By contrast, gas mass measures the hot-gas reservoir and relates to total mass through the gas fraction, $f_{\rm gas}=\Mgas/M$, which in massive, relaxed clusters approaches a nearly universal value slightly below the cosmic baryon fraction, $\Omega_{\rm b}/\Omega_{\rm m}$ \citep{ParamsFromClusters,Mantz2014fgas,Eckert2019XCOP}. Because X-ray imaging constrains the gas density and SZ imaging the thermal pressure, combining them can distinguish aspects of intracluster-medium structure that neither integrated quantity captures alone \citep{arnaud10,Planck2011XI}.

Gas mass is an established mass proxy in its own right and can be measured from X-ray imaging alone \citep{Kravtsov06}. Chandra measurements established how the enclosed gas fraction depends on cluster mass and radius \citep{Vikhlinin2006}, and in the simulations of \citet{Fabjan2011}, gas mass gives the smallest mass scatter, whereas $Y_X$ is less sensitive to the assumed gas physics. Recent comparisons using IllustrisTNG, TNG-Cluster, and FLAMINGO reinforce gas mass as a competitive high-mass proxy while resolving its mass dependence \citep{Aljamal2025}. This motivates treating gas mass alongside SZ as an established baseline to improve.

The simplicity of these integrated estimators also leaves out potentially informative structural information. Cooling, core-feedback, dynamical state, and accretion history all affect the baryon distribution and thermalization at fixed mass \citep{ClusterFormation,Lau09,Green20,Pop22a}. Gas-mass slopes and thermal-observable covariance can also vary with mass and simulation physics \citep{LeBrun2017,Truong2018,Farahi2018,Aljamal2025}. Secondary measurements of the gas and pressure distribution can therefore help distinguish clusters with similar integrated signals but different masses. Hydrostatic reconstruction uses radial profiles more fully, but it requires reliable pressure gradients and is sensitive to non-thermal pressure support \citep{Lau13,Nelson14a}. In simulations, hydrostatic masses are biased low by $b\approx0.1$--0.2 with $\sim$10--25\% halo-to-halo scatter, and both grow toward large radii \citep{Nelson14a,Gianfagna2023,Kay2024,Braspenning2024HSE}. Hydrostatic masses nevertheless reach high statistical precision for sufficiently deep, extended data \citep{Ettori2019XCOP}.

Our starting point is \citet{jaySR}, who augmented the SZ mass proxy with gas concentration, $c_{\rm gas}=M_{\rm gas}(<R_{200c}/2)/M_{\rm gas}(<R_{200c})$. Their compact correction, $M\propto Y_{\rm SZ}^{3/5}(1-a c_{\rm gas})$, reduced the reported scatter by approximately 20--30\% over the typical $Y_{200c}$ mass proxy for high-mass clusters with $M_{200c} \gtrsim 10^{14}\,h^{-1}\,{\rm M}_\odot$. However, due to the limited box size of the TNG300-1 simulation, only $\sim$200 clusters had a mass greater than $10^{14}\,h^{-1}\,{\rm M}_\odot$. The recent MillenniumTNG (MTNG) simulation combines the resolution and baryonic physics of the IllustrisTNG simulation with the larger volume of the dark matter-only Millennium simulation \citep[][]{MTNGClusters}, providing a promising opportunity to analyze a larger number of higher-mass galaxy clusters. We use this larger simulated population to examine whether the same compact correction and broader structural information remain useful.

Our central question is how much compact analytic corrections that add cluster structure can improve the precision of the established SZ and gas-mass proxies. We compare each correction both with its uncorrected relation and with the hydrostatic mass reconstructed from the same simulated profiles, which we adopt as our baseline. We also state the data that each correction requires.

How useful a structural correction is depends on how well its additional inputs can be measured. The NIKA2 SZ Large Program (LPSZ) combines high-resolution SZ observations with X-ray data for 38 SZ-selected clusters at $0.5<z<0.9$ \citep{Perotto2024LPSZ}. LPSZ derives hydrostatic masses from the pressure and density profiles and models the SZ signal at fixed mass \citep[equation~2]{MoyerAnin2024}, and individual NIKA2/XMM-Newton analyses show how the two profiles jointly constrain cluster thermodynamics \citep{Ruppin2018,Keruzore2020}. MUSTANG-2 also provides resolved pressure and mass measurements \citep{Romero2020MUSTANG}. For nearby clusters, X-COP combines X-ray and SZ profiles \citep{Ghirardini2019XCOP}, and CHEX-MATE provides XMM-Newton profiles for a Planck-selected sample \citep{CHEXMATE2021}. These samples are small compared with survey catalogs. For most SO clusters, the available data will be the SO SZ maps, with X-ray imaging from eROSITA where the two surveys overlap \citep{SO2025}, so we also derive proxies for these more limited data.

Machine learning offers a systematic way to test whether secondary observables carry mass information beyond a scaling relation. Random forests (RFs), which average many decision trees and capture nonlinear dependencies, improve mass estimates from mock X-ray observations by combining luminosity with morphological indicators \citep{Green19}, and their feature attributions identify which inputs are worth retaining. The dependencies an RF captures are difficult to interpret, however, and do not prescribe an analytic proxy \citep{Breiman2001}. Symbolic regression (SR) supplies one by searching over both mathematical forms and their coefficients for expressions that trade accuracy against complexity \citep{Cranmer2023PySR}. This progression from flexible prediction to a compact equation follows the cluster-mass approach of \citet{jaySR}.

Large language model (LLM) agents offer a complementary way to propose such equations: they can read variable descriptions, inspect numerical feedback, and revise their proposals. Coupling an LLM proposer to an executable evaluator has been used for program search \citep[FunSearch;][]{RomeraParedes2024}, for equation discovery with fitted numerical parameters \citep[LLM-SR;][]{Shojaee2025LLMSR}, and, in astronomy, for revising galaxy spectral-energy-distribution models \citep[Mephisto;][]{Sun2025Mephisto}. We therefore use an LLM agent to propose compact corrections, while a separate scorer fits their coefficients and judges their predictive performance.

In this paper, we address these questions with the MillenniumTNG simulation. We first compare the SZ, gas-mass, and hydrostatic mass estimators, and find that the two integrated relations, Y--M and gas mass, have much lower log-mass scatter than the hydrostatic mass (7.6 and 7.3\%, against 19\%). We then search for analytic corrections to these two relations that add one or a few measurements of cluster structure, such as how centrally concentrated the gas or pressure is. We carry out the search separately for several observational regimes, by which we mean combinations of available data: SZ only, X-ray only, joint SZ and X-ray, and joint SZ, X-ray, and stellar measurements. Within each regime, we use random forests to identify which secondary measurements carry mass information beyond the uncorrected relation, and we use PySR and an LLM agent to search for compact expressions in those measurements. We calibrate the selected expressions, their uncorrected relations, and the hydrostatic baseline on training data, and compare their scatter and bias on a common held-out evaluation set. All inputs are measured from intrinsic, three-dimensional simulated profiles, so they describe the information available in principle rather than quantities that can be observed directly. Applying the resulting estimators to observed clusters would therefore require recovering their inputs from projected observations and calibrating their mass scale externally, for example with weak lensing, and their use in abundance cosmology would also require population and selection modelling.

Section~\ref{sec:data} defines the sample and observables; Section~\ref{sec:methods} describes feature curation, discovery, and calibration; Section~\ref{sec:results} presents the common comparison and the final equations. Section~\ref{sec:discussion} connects the results to previous proxy work and observational use. The appendices document the hydrostatic baseline construction, the self-similar-slope calibrations, alternative forms of the stellar-to-gas correction, the information screen across observational regimes, search repeatability, agent provenance, aperture and kernel sensitivity, snapshot dependence, and residual feature dependence.

\section{Simulated clusters and their properties}
\label{sec:data}

This section defines the simulated halo population and the observables we derive from it: the pressure, gas-mass, and hydrostatic profiles, and the integrated observables and secondary features computed from them. Every estimator uses the same halos and the same profiles, so the SZ, gas-mass, and hydrostatic estimators can be compared directly.

\subsection{Simulation, snapshots, and selection}
We use the hydrodynamical MillenniumTNG run MTNG-L500-4320-A \citep{MTNGClusters}, at the two redshift snapshots $z=0$ and $0.5$. The cosmology for this simulation is a flat $\Lambda$CDM with $h=0.6774$ and $\Omega_{\rm m}=0.3089$, and $E(z)\equiv H(z)/H_0=[\Omega_{\rm m}(1+z)^3+1-\Omega_{\rm m}]^{1/2}.$

We base our definitions on the true spherical-overdensity mass $M_{200c}$ within $R_{200c}$, where the mean enclosed density is $200\rho_c(z)$ and $\rho_c(z)=3H(z)^2/(8\pi G)$. Masses are quoted in ${\rm M}_\odot$ unless an explicit $h^{-1}$ is present.

The group catalogs of the two snapshots contain 69,020 halos (37,371 at $z=0$, 31,649 at $z=0.5$). We imposed a mass cut, selecting $M_{200c}>10^{14}h^{-1}\,{\rm M}_\odot\simeq1.48\times10^{14}\,{\rm M}_\odot$, which left 3453 objects. After a quality cut on the pressure-profile fit (Section~\ref{sec:profiles}), the final sample is 3430 halos (2326 at $z=0$ and 1104 at $z=0.5$).

Each halo has spherically averaged radial profiles of the electron pressure, electron density, and stellar-mass information, in 128 radial bins out to $2.5R_{200c}$, logarithmically spaced above $0.03R_{200c}$. We converted the catalog's comoving profile units to physical radii, pressure, density, and enclosed quantities before evaluating hydrostatic derivatives and overdensity conditions. 

\subsection{Pressure, gas mass, and hydrostatic profiles}
\label{sec:profiles}

For fully ionized gas of hydrogen mass fraction $X_{\rm H}=0.76$, the electron-density gas mass is
\begin{equation}
M_{\rm gas}(<R)=\mu_e m_p\int_0^R n_e(r)\,4\pi r^2\,\mathrm dr,
\label{eq:mgas}
\end{equation}
where $\mu_e=2/(1+X_{\rm H})$ is the mean molecular weight per electron and $m_p$ is the proton mass. We compute $M_{\mathrm{gas}}$ from the electron density profile $n_e(r)$ rather than using the simulation-only sum of gas-particle masses, since observationally, $M_{\mathrm{gas}}$ is derived from the density profile inferred from X-ray surface brightness \citep{vvGasMass, crostonGasMass}. 

The hydrostatic profile is
\begin{equation}
M_{\rm HSE}(<r)=-\frac{r P_{\rm th}(r)}{G\rho_{\rm gas}(r)}
\frac{\mathrm d\ln P_{\rm th}}{\mathrm d\ln r},
\label{eq:hse}
\end{equation}
where pressure and density are read from the halo profiles and the logarithmic pressure slope comes from the parametric fit described below. Here $P_{\rm th}=(\mu_e/\mu)P_e$ is the total thermal gas pressure, with mean molecular weight $\mu=4/(3+5X_{\rm H})$, $\rho_{\rm gas}=\mu_e m_p n_e$ is the gas density, and $G$ is the gravitational constant. We evaluated it at a self-consistent hydrostatic radius $\widehat R_{\rm HSE}$, where the enclosed hydrostatic mass reaches a mean density of $200\rho_c(z)$, with the fit window at $0.10$--$1.20\,\widehat R_{\rm HSE}$ (Section~\ref{sec:aperture}). This is the usual spherical thermal hydrostatic estimator \citep{Lau13,Nelson14a}. The hydrostatic mass departs from the true mass because of non-thermal pressure support, asphericity, and reconstruction choices \citep{Pratt19,Nelson14a,Rasia2006}.

Equation~\eqref{eq:hse} requires the logarithmic pressure slope. Differentiating a noisy pressure profile amplifies its noise, so we follow the common approach of fitting a parametric pressure model \citep{Nagai07b,arnaud10}. We fitted a generalized Navarro--Frenk--White (gNFW) form in log space,
\begin{equation}
  P(r)=P_0/[u^{\gamma_{\rm P}}(1+u^{\alpha_{\rm P}})^{(\beta_{\rm P}-\gamma_{\rm P})/\alpha_{\rm P}}],\qquad u=r/r_c,
    \label{eq:gnfw}
\end{equation}
with $\alpha_{\rm P}=1$ and $\gamma_{\rm P}=0.3$ held fixed, and free normalization $P_0$, scale radius $r_c$ (Mpc), and outer slope $\beta_{\rm P}$. The fit is an unweighted least-squares fit of $\ln P_e$ against $\ln r$ over $0.10$--$1.20$ times the radius of interest. We chose this fit range to maintain a lever arm around $R_{200c}$ and exclude the core, where cooling and active galactic nucleus (AGN) feedback drive the largest halo-to-halo pressure variations \citep{arnaud10,Planelles2017}. We also used this fit, over $0.10$--$1.20\,R_{200c}$, to select the sample, which removed 23 of the 3453 halos; Appendix~\ref{app:hse} gives the selection criteria and illustrates the fits.

Note that all our profiles are intrinsic and spherically averaged, without projection, gas clumping, or measurement noise. We expect each of these effects to add scatter to observed inputs, so the scatters reported here are likely lower than those achievable in observed clusters. Section~\ref{sec:benchmarks} discusses how they affect the comparison with the hydrostatic baseline. 

\subsection{Integrated observables and concentration features}
\label{sec:observables}
Our SZ observable is
\begin{equation}
Y_{\rm SZ}(<R)=\frac{\sigma_{\rm T}}{m_ec^2}\int_0^R P_e(r)\,4\pi r^2\,\mathrm dr,
\label{eq:Y}
\end{equation}
which has dimensions of area and corresponds to a spherical thermal-energy measure.

The familiar self-similar scalings are $Y\propto E(z)^{2/3}M^{5/3}$ and $M_{\rm gas}\propto M$ at constant gas fraction \citep{Nagai06,Kravtsov06,Aljamal2025}. They motivate the two self-similar base relations:
\begin{equation}
\begin{gathered}
\widehat M=A\,E(z)^{-2/5}\,Y(<R)^{3/5},\\
\widehat M=A\,M_{\rm gas}(<R),
\end{gathered}
\label{eq:bases}
\end{equation}
where the normalization $A$ is calibrated separately for each relation. 

We then define profile concentration features. At the reference aperture $R$ defined in Section~\ref{sec:aperture},
\begin{equation}
c_Y=\frac{Y(<R/2)}{Y(<R)},\qquad
c_{\rm gas}=\frac{M_{\rm gas}(<R/2)}{M_{\rm gas}(<R)}.
\label{eq:concs}
\end{equation}
These dimensionless ratios describe the radial distribution of pressure and gas. They can encode thermal structure, baryon redistribution, and assembly history. Both of these secondary features follow \citet{jaySR}. Because we compute them from three-dimensional profiles, an observational analysis must recover them by deprojecting X-ray and SZ data, or replace them with projected analogues (Section~\ref{sec:observer}).

We also consider the hydrostatic concentration, $c_{\rm HSE}=R/r_s$, where $r_s$ is the scale radius obtained by fitting a gNFW enclosed-mass profile to the reconstructed hydrostatic profile. This follows the standard halo concentration \citep{NFW97}, which traces assembly history \citep{Wechsler2002} and has been shown to affect the scatter of cluster mass-observable relations \citep{Yang09}. We used this definition instead of the ratio $\Mhse(<R/2)/\Mhse(<R)$, since unlike the cumulative integrals $\Ysz$ and $\Mgas$, $\Mhse(r)$ is a local estimator (equation~\eqref{eq:hse}), so such a ratio would depend on the profile at only two radii.

We define the local temperature feature $kT(R)=\mu m_pP_{\rm th}(R)/\rho_{\rm gas}(R)$, in units keV. We also constructed
\begin{equation}
Y_{X,\mathrm{mw}}=M_{\rm gas}(<R)\,
\frac{\int_{0.15R}^{R}kT(r)\,\mathrm dM_{\rm gas}(r)}
{M_{\rm gas}(<R)-M_{\rm gas}(<0.15R)}.
\label{eq:yxmw}
\end{equation}
Here we used our full-aperture gas-mass definition, while the temperature is gas-mass-weighted over the core-excised annulus. Conventional $Y_X=M_{\rm gas}T_X$ uses an X-ray spectroscopic temperature \citep{Kravtsov06,Mazzotta2004}, not our mass-weighted version. Observed temperatures differ from mass-weighted ones in simulations by an amount that depends on the cluster's thermal complexity and the simulated gas physics \citep{Mazzotta2004,Valdarnini2006,Biffi2014}. Our $Y_{X,\mathrm{mw}}$ is thus an idealized secondary thermal feature and not a conventional $Y_X$ proxy. 

We consider total stellar mass $M_\star(<R)$, which sums the spherical stellar component. It traces a baryon partition complementary to the hot gas, and correlates tightly with halo mass in observed clusters \citep{Kravtsov2018,Gonzalez2013}, although observational stellar masses require cluster membership \citep{Gonzalez2013,Giodini2009}, stellar-population modelling \citep{Shan2015}, and a treatment of diffuse intracluster light \citep{Gonzalez2007,Zibetti2005}.

Lastly, we consider the two mass fractions $M_\star/M_{\rm gas}$ and $f_{\rm gas,HSE}=M_{\rm gas}/M_{\rm HSE}$. The stellar-to-gas ratio was among the most important features in the analytic correction search of \citet{jaySR}. The hydrostatic gas fraction measures departures from the near-universal gas fraction of massive clusters \citep{Vikhlinin2006,Mantz2014fgas}, and it is used to probe hydrostatic bias and non-thermal pressure support \citep{Eckert2019XCOP}.

\section{Methods}
\label{sec:methods}

\subsection{Training, cross-validation, and evaluation sets}
\label{sec:split}
We split the 3430 halos into a training set of 2742 halos (1862 at $z=0$ and 880 at $z=0.5$) and a held-out evaluation set of 688 halos (464 and 224, respectively). This split holds out $\sim20$\% of the halos in each of 20 strata (two snapshots by ten equal-count $M_{200c}$ bins). Each step of the equation search (feature curation, random-forest (RF) benchmarks, PySR, and agent search) used only the training set. We then used the evaluation set for the final equation evaluation (Section~\ref{sec:final}).

We compared models within the training set with five-fold cross-validation (CV) repeated five times \citep{BouckaertFrank2004}, hereafter 5$\times$5 CV. In each repeat, we divided the training halos at random into five folds of equal size, stratified by snapshot and mass in the same way as the training/evaluation split. We fitted each model to four of the folds, 80\% of the training halos, and predicted the remaining fold, rotating through all five so that every training halo received one out-of-fold prediction per repeat. The five repeats used independent random divisions, giving 25 fits. In every fit, we refitted all fitted quantities, including the aperture normalization, the analytic constants, and the RF models. We define the CV scatter, $\overline\sigma$, as the log scatter (equation~\eqref{eq:metrics}) of the out-of-fold predictions, averaged over the five repeats. Sections~\ref{sec:rf}--\ref{sec:agent} describe how each stage used these fits.

\label{sec:metrics}
For every estimator, including the gas-mass and hydrostatic estimators, the target is $M_{200c}$, and the log residual of halo $i$ is
\begin{equation}
\ell_i=\ln(\widehat M_i/M_{200c,i}),\qquad
\varepsilon_i=\exp(\ell_i)-1.
\end{equation}
Analytic calibration minimizes unweighted squared log error. This treats over- and underestimation symmetrically and is consistent with a lognormal residual model. We report
\begin{align}
\sigln&=\left\langle(\ell-\langle\ell\rangle)^2\right\rangle^{1/2},\nonumber\\
 b_{\ln}&=\langle\ell\rangle,
\label{eq:metrics}
\end{align}
where $\langle\cdot\rangle$ averages over the halos being scored (a validation part or the evaluation set).
At small scatter, $\sigln$ approximates fractional scatter. A global amplitude changes bias $b_{\ln}$ but not scatter $\sigln$, so the amplitude-only hydrostatic baseline can be compared on scatter alone.

\subsection{Proxy-defined apertures}
\label{sec:aperture}
An observer does not know the true $R_{200c}$ of a cluster and must measure integrated quantities within an aperture estimated from the data. We approximated these conditions by measuring every input within an aperture estimated from the uncorrected relation itself, as in the iterative proxy-derived apertures of cluster analyses \citep{Kravtsov06,arnaud10,Planck2011XI}. We first fitted the normalization of each uncorrected relation using the true radii of the training halos, within each CV fit and on the full training set for the final calibration:
\begin{align}
\ln A_{{\rm ref},Y}
 &=\bigl\langle\ln M_{200c}-\tfrac35\ln Y(<R_{200c})\nonumber\\
 &\qquad+\tfrac25\ln E(z)\bigr\rangle_{\rm train},\nonumber\\
\ln A_{{\rm ref},g}
 &=\left\langle\ln M_{200c}-\ln M_{\rm gas}(<R_{200c})\right\rangle_{\rm train}.
\label{eq:refcal}
\end{align}
For each halo, we then estimated the aperture radius by solving
\begin{equation}
\widehat R_{\rm ref}^{\,3}=\frac{3}{4\pi\,200\rho_c(z)}
\begin{cases}
A_{{\rm ref},Y}E(z)^{-2/5}Y(<\widehat R_{\rm ref})^{3/5},\\
A_{{\rm ref},g}M_{\rm gas}(<\widehat R_{\rm ref}).
\end{cases}
\label{eq:radius}
\end{equation}
We determined the aperture separately for each relation. All corrections use secondary features read at the aperture defined by the base proxy to which they are applied. The hydrostatic baseline follows the same principle with its own estimator: we fitted equation~\eqref{eq:gnfw} over $0.10$--$1.20\,\widehat R_{\rm HSE}$ and iterated $\widehat R_{\rm HSE}$ until $M_{\rm HSE}(<\widehat R_{\rm HSE})=\tfrac{4\pi}{3}200\rho_c(z)\widehat R_{\rm HSE}^{3}$ (Appendix~\ref{app:hse}). The hydrostatic secondary features, $f_{\rm gas,HSE}$ and $c_{\rm HSE}$, use this fit, read at the relation's proxy-defined aperture.

\subsection{Random forests and feature selection}
\label{sec:rf}
\label{sec:features}
Following \citet{jaySR}, we used RF models to measure how much predictive information a feature set contains, and we used feature importance attributions to explain which features hold the most predictive information. We regress RF models on log mass relative to the self-similar relation: $\ln M+\tfrac25\ln E(z)-\tfrac35\ln Y$ for SZ, or $\ln M-\ln M_{\rm gas}$ for gas mass. We used 300 trees, minimum leaf size five, unrestricted depth, and random seed zero \citep{scikit-learn}. We fitted the final RFs on all training halos using the joint search features in Table~\ref{tab:features}. 

We construct feature importance attributions using TreeSHAP values \citep{shapTree}, computed out of fold on training halos. We rank features by their mean absolute contribution. Correlated observables share attribution, so these rankings describe how a particular RF uses the features rather than their independent importance.

We also used RF models to screen how much information each observational regime adds to each relation (Appendix~\ref{app:screen}), and to select the inputs for the equation search, as follows. These models pool scores from all five repeats of the shared 5$\times$5 CV, fitting the RF correction and aperture normalization within each training fold. The SHAP attributions of these models guide the reduced input curation in Table~\ref{tab:features}.

We first grouped all features into broad sets by the data needed to measure them: SZ, X-ray, and stellar. We assigned each feature according to how we computed it. For example, our hydrostatic quantities and temperatures are derived from both the pressure and the density profiles, so they belong to the SZ + X-ray set, even though X-ray spectroscopy alone can also measure a temperature. These broad sets let us compare the relations under the same data availability in an information screen (Appendix~\ref{app:screen}). The screen measures how much mass information a flexible model can extract from each regime; this matters because survey detections, resolved SZ maps, X-ray imaging and spectroscopy, and stellar measurements differ in coverage and requirements \citep{Hilton2021ACT,Keruzore2020,Ettori2019XCOP,CHEXMATE2021}.

To study corrections to a particular base relation, we next constructed base-specific secondary-feature pools from the broad feature sets. For each base proxy, we removed its own direct observable and ratios with that observable in their denominator. These rules stop a correction from reusing or cancelling the base observable, so the base observable enters only through the analytic base relation. Specifically, we exclude $M_\star/\Mgas$ from the correction to $\Mgas$ and $\Mgas/\Mhse$ from the correction to $\Mhse$. We retained these ratios for other bases, where this cancellation does not occur.

For each relation, we fitted an RF correction to its secondary-feature pool and used the SHAP rankings to remove the least informative features, along with the remaining integrated observables ($\Mgas$, $\Mhse$, and $\Ysz$; Section~\ref{sec:feature-importance}). This gives the reduced feature sets in Table~\ref{tab:features}, which are the inputs to PySR, the agent, and the matched-input RF references, so the analytic searches and the matched RF references receive the same information.

\begin{table*}
\centering
\caption{\textbf{Secondary inputs available to the equation searches and the matched-input random-forest (RF) models.} Each row lists the features that corrections to one base relation may use in one observational regime, measured within the proxy-defined aperture of that base relation. We ran the large language model (LLM) agent only in the broadest regime; the last column gives the PySR wall time per seed. Before fitting, we divide the stellar mass by $10^{12}\,{\rm M}_\odot$ and $Y_{X,\mathrm{mw}}$ by $10^{14}\,{\rm M}_\odot\,\mathrm{keV}$. The broad RF models of Fig.~\ref{fig:shap} use additional integrated inputs (Section~\ref{sec:feature-importance}).}
\label{tab:features}
\small
\begin{tabular}{llll}
\toprule
Base & Regime & Secondary features & PySR / Agent run \\
\midrule
$E(z)^{-2/5}Y^{3/5}$ & SZ & $c_Y$ & 30 min PySR \\
& SZ + X-ray & $c_{\rm gas},f_{\rm gas,HSE},c_{\rm HSE},kT(R),c_Y$ & 2 h PySR\\
& SZ + X-ray + Stellar + mass ratios & preceding row plus $M_\star,M_\star/M_{\rm gas}$ & 2 h PySR and Agent\\
$M_{\rm gas}$ & X-ray & $c_{\rm gas}$ & 30 min PySR \\
& SZ + X-ray & $c_{\rm gas},f_{\rm gas,HSE},kT(R),Y_{X,\mathrm{mw}},c_{\rm HSE}$ & 2 h PySR\\
& SZ + X-ray + Stellar + mass ratios & preceding row plus $M_\star$ & 2 h PySR and Agent\\
\bottomrule
\end{tabular}
\end{table*}

\subsection{Symbolic regression}
\label{sec:pysr}

Symbolic regression searches for closed-form expressions that trade accuracy against complexity \citep{cranmer2020discovering,Cranmer2023PySR}. We used PySR to search for positive multiplicative corrections $f(\boldsymbol x)$ using arithmetic, powers, exponentials, and logarithms \citep{pysr,Cranmer2023PySR}. Each PySR search fitted the full training set using PySR's own in-sample loss. We set the maximum expression size to 15 and the maximum depth to 10, with restrictions on nested inverse functions and exponents to limit redundant expression forms in the search. 

We used three seeds for each of six base/regime combinations, giving 18 production searches. Restricted one-feature searches received 30 minutes per seed and broader searches two hours. Comparing seeds tests whether the stochastic search finds the same expressions on the same data. Each search returns a Pareto front, the best expression found at each complexity. Within each relation and regime, we pooled the three seeds by keeping the expression with the lowest in-sample loss at each complexity. We then refitted and rescored these expressions with the 5$\times$5 CV (Section~\ref{sec:split}).

Comparison complexity $\mathcal{C}$ follows the PySR node-count convention: each operator, variable, and numerical constant contributes one node \citep{Cranmer2023PySR}. We counted the complexity of each expression in the form returned by the search. The search returned the exponential corrections as $a^{c}$, with three nodes, which we write as $\exp(Bc)$ with $B=\ln a$. We wrap each expression in a free amplitude and do not count it, because every candidate receives the same fitted amplitude; an overall multiplicative constant in an expression is absorbed into it. PySR scores the expressions on its front by the reduction in logarithmic loss per added complexity. We adapted that score to cross-validation by replacing PySR's in-sample search loss with $\overline\sigma^2$, the square of the CV scatter. We select the expression that maximizes
\begin{equation}
s_j=-\frac{\ln\overline\sigma_j^2-\ln\overline\sigma_{j-1}^2}{\mathcal{C}_j-\mathcal{C}_{j-1}},
\label{eq:selection}
\end{equation}
where $j$ indexes the expressions on a front in order of increasing complexity, and the front includes the constant correction at complexity 0. We applied equation~\eqref{eq:selection} within each observational regime, giving one mass proxy for each combination of available data. We fitted every model, including the PySR expressions, the RF models, and the final calibrations, by minimizing the squared log residual, so $\overline\sigma^2$ is the fitting loss evaluated out of fold. Because each expression has a free amplitude, its bias $b_{\ln}$ is close to zero and does not distinguish between candidates. Equation~\eqref{eq:selection} is therefore a rule for choosing among fitted expressions, not a fitting objective: it selects the expression whose step along the front gives the largest fractional reduction in scatter per unit of added complexity, rather than the lowest-scatter expression, which is usually the most complex.

\subsection{Agent-assisted expression discovery}
\label{sec:agent}
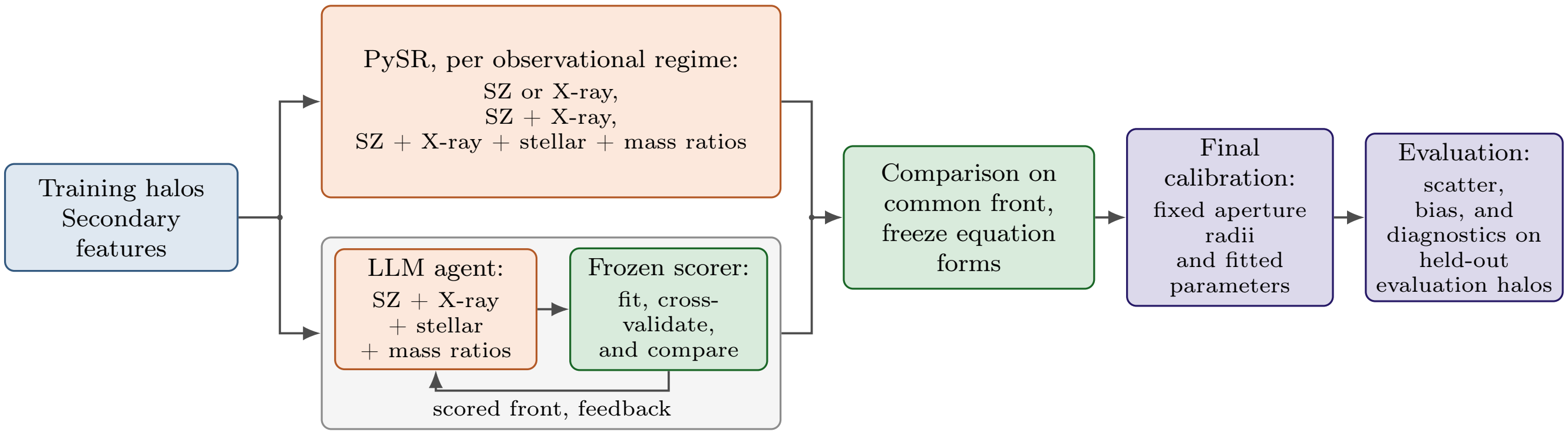
\begin{figure*}
\centering
\begin{tikzpicture}[
  font=\footnotesize,
  stage/.style={draw=#1!75!black, fill=#1!17, rounded corners=3pt, line width=0.6pt,
                align=center, inner sep=3pt, text=black},
  box/.style={stage=#1, text width=21mm, minimum height=16mm},
  arr/.style={-{Latex[length=2mm,width=1.6mm]}, line width=0.7pt, draw=black!70},
  line/.style={line width=0.7pt, draw=black!70},
  lab/.style={font=\fontsize{6.6pt}{8pt}\selectfont, text=black, align=center},
]
\def\laneY{1.3}        %
\def\laneH{2.15}       %
\def\laneL{2.25}       %
\def\laneR{7.4}        %
\def\forkL{1.78}       %
\def\forkR{7.75}       %

\node[box=cdata, text width=24mm, minimum height=12mm] (dev) at (0,0)
  {\ttl{Training halos\\ Secondary features}};

\node[stage=cprop, minimum width={\laneR cm-\laneL cm}, minimum height=\laneH cm,
      text width=46mm] (pysr) at ({(\laneL+\laneR)/2},\laneY)
  {\ttl{PySR, per observational regime:}
   \dtl{SZ or X-ray,\\ SZ + X-ray,\\ SZ + X-ray + stellar + mass ratios}};

\node[stage=black, draw=black!45, fill=black!4, minimum width={\laneR cm-\laneL cm}, minimum height=\laneH cm]
      (loop) at ({(\laneL+\laneR)/2},-\laneY) {};
\node[box=cprop, text width=20.5mm, minimum height=13mm, anchor=west]
      (agent) at ($(loop.west)+(0.15,0.27)$)
  {\ttl{LLM agent:}\dtl{SZ + X-ray + stellar\\ + mass ratios}};
\node[box=cscore, text width=20mm, minimum height=13mm, anchor=east]
      (score) at ($(loop.east)+(-0.15,0.27)$)
  {\ttl{Frozen scorer:}\dtl{fit, cross-validate,\\ and compare}};
\draw[arr] (agent) -- (score);
\draw[arr] (score.south) -- ++(0,-0.22) -| node[lab, below, pos=0.25]{scored front, feedback}
      (agent.south);

\node[box=cscore, text width=26mm] (cmp) at (9.515,0)
  {\ttl{Comparison on\\ common front,\\ freeze equation forms}};
\node[box=cfinal, text width=21mm] (cal) at (12.445,0)
  {\ttl{Final calibration:}\dtl{fixed aperture radii\\ and fitted parameters}};
\node[box=cfinal, text width=20mm] (ev) at (15.075,0)
  {\ttl{Evaluation:}\dtl{scatter, bias, and\\ diagnostics on\\ held-out evaluation halos}};

\draw[line] (dev.east) -- (\forkL,0);
\draw[arr] (\forkL,0) |- (pysr.west);
\draw[arr] (\forkL,0) |- (loop.west);
\draw[line] (pysr.east) -| (\forkR,0);
\draw[line] (loop.east) -| (\forkR,0);
\draw[arr] (\forkR,0) -- (cmp.west);
\draw[arr] (cmp) -- (cal);
\draw[arr] (cal) -- (ev);
\fill[black!70] (\forkL,0) circle (0.9pt) (\forkR,0) circle (0.9pt);

\end{tikzpicture}
\caption{\textbf{Mass-proxy discovery and calibration workflow.} Training halos and their secondary features (blue) are fed into two parallel equation searches (orange): PySR, run separately on each observational regime, and a large language model (LLM) agent loop, run only on the SZ + X-ray + stellar + mass-ratio feature set. In each iteration of the agent discovery loop, the frozen scorer (green) fits constants, compares the candidate equation to the accepted score-complexity front, and returns the scored front and feedback to the next LLM proposer agent. The same scorer then re-scores the final PySR and agent fronts, and selects one equation per observational regime from the PySR front, and for the joint regime from the union of the PySR and agent fronts, using equation~\eqref{eq:selection}. The frozen equations are then calibrated on the full training set at fixed proxy-defined radii and evaluated on the held-out evaluation halos (purple).}
\label{fig:workflow}
\end{figure*}

Separately from PySR, we ran an LLM agent on the SZ + X-ray + Stellar + mass ratios feature set of each relation (Table~\ref{tab:features}), to test whether a different proposal mechanism under the same scorer finds better compact equations. The agent works in a loop of sessions (Fig.~\ref{fig:workflow}). Each session is a single invocation of the agent that ends with one proposed correction. In it, the agent reads the allowed features and their definitions, the current accepted scatter--complexity front, and the scorer's feedback on all earlier proposals, and it can consult the literature and run sandboxed calculations on the training data before submitting an expression. A separate, frozen scorer then fits the constants of the expression within each training fold of the shared 5$\times$5 CV and accepts it only if it beats every accepted expression of equal or lower complexity, by a paired statistic corrected for the overlap of the CV training sets, $t_{\rm corr}>2.33$ \citep{NadeauBengio2003}, which corresponds to a 1\% one-sided false-acceptance rate. The updated front and the feedback pass to the next session, so later proposals can build on accepted expressions and avoid rejected ones. The agent cannot change the scorer or read the evaluation data.

We ran the agent once for each relation. Each run was capped at 80 sessions of at most 900\,s and US\$1 each, and both runs used all 80. Appendix~\ref{app:agent} gives the acceptance statistic, the stopping rule, the model, and the tools available to the agent. We restricted the final agent/PySR comparison to the SZ + X-ray + Stellar + mass ratios regime, rescored the accepted agent front alongside the pooled PySR front, and applied equation~\eqref{eq:selection} to their union for the joint recommendation. 

\subsection{Final calibration, evaluation, and uncertainties}
\label{sec:final}

During the analytic correction equation search, we held the $\Ysz$ slope at $3/5$ and the $\Mgas$ slope at 1. This keeps the scoring identical for every correction. The final calibration, however, fits a separate slope, $\alpha$ or $\beta$, for every analytic equation (the free-slope forms). This follows how observational scaling relations normally fit a normalization and slope, and both simulation and X-ray studies demonstrate that allowing the gas or thermal-proxy slope to vary can change the measured scatter \citep{Kravtsov06,Arnaud2007,Mantz2016}. Following the standard treatment of hydrostatic bias as a single multiplicative factor $(1-b)$ \citep{Planck2014XX,Planck15,Pratt19}, the hydrostatic baseline receives a free amplitude but no free slope. 

For the Y--M relation, we do not refit the exponent of the redshift scaling relation $E(z)^{-2/5}$, even when $\alpha$ varies, because we chose not to fit redshift evolution from only two snapshots. Observed pressure profiles evolve consistently with self-similarity out to $R_{500c}$ \citep{Baraldi2026}.

The selected Y--M concentration corrections are exponentials, linear in $c$ within $\ln M$, whereas multi-observable scaling relations conventionally use power laws, linear in $\ln c$. To test this choice, after the evaluation we also calibrated the power laws $E(z)^{-2/5}Y^\alpha c_Y^{q}$ and $E(z)^{-2/5}Y^\alpha c_{\rm gas}^{q}$, which have the same complexity as the selected exponentials. They do not change the selection (Fig.~\ref{fig:scatter-y}; Section~\ref{sec:wadekar}).

We applied one further post-search test, to the gas-mass correction selected in the joint regime. Because $Y_{X,\rm mw}=M_{\rm gas}T_{\rm mw}$, its argument, $M_\star/Y_{X,\rm mw}$, is a stellar-to-gas mass ratio divided by a temperature, and the denominator rule (Section~\ref{sec:features}) left neither the search nor the matched-input RF a way to use that ratio without the temperature. We therefore refitted the correction without the temperature, as the power law $(M_\star/M_{\rm gas})^{S}$. We deliver this power law because its exponent does not depend on the stellar-mass normalization: rescaling every stellar mass by a constant factor, for example through the initial mass function or a missing fraction of intracluster light, changes only the amplitude $a$, which an external calibration fits in any case. Appendix~\ref{app:forms} compares it with two other forms of the same complexity. Like the power-law concentration forms, we scored these forms after the evaluation, with the same 5$\times$5 CV and fixed slope on the training set. We also refitted the gas-mass RF reference with $M_\star/M_{\rm gas}$ added to its inputs.

After calibration on the full training set, we evaluated the predictions on the 688 evaluation halos without refitting or replacing any equation.

We quantify the relative improvement of a correction over its uncorrected relation as $1-\sigln/\sigln^{\rm ref}$, with $\sigln^{\rm ref}$ the scatter of the uncorrected relation, and its improvement over the hydrostatic baseline as $1-\sigln/\sigln^{\rm HSE}$. Because all models are evaluated on identical halo sets, we also quote the uncertainty on the difference in scatter between two models, which is smaller than the uncertainty on either scatter alone.

We estimated uncertainties on the evaluation-set statistics with 4000 bootstrap resamples of the 688 evaluation halos, drawn with replacement separately within each snapshot (464 and 224 halos), and used the same resamples for every model. We did not refit coefficients or apertures for each resample. We report the 16th--84th percentile range, approximately a 68\% interval, following \citet[their fig.~6]{Farahi2022}. For the coefficient uncertainties in Table~\ref{tab:coefficients}, we instead refitted every equation to 4000 resamples of the 2742 training halos, drawn in the same way, with the proxy-defined apertures held fixed.

\section{Results}
\label{sec:results}

\subsection{Information screen and feature importance}
\label{sec:feature-importance}
Before searching for compact corrections, we screen how much mass information each observational regime adds to each relation under a common RF correction (Appendix~\ref{app:screen}). In the 5$\times$5 CV, RF corrections using SZ, X-ray, and stellar information reduce the scatters of the fixed-slope Y--M and gas-mass relations from 0.0789 and 0.0785 to about 0.050, whereas the scatter of the corrected hydrostatic mass decreases only from 0.1885 to about 0.11. We therefore search for compact corrections to the Y--M and gas-mass relations only, and use the hydrostatic mass as the baseline for our proxies (Section~\ref{sec:prescriptions}).

\begin{figure*}
\centering
\includegraphics[width=.96\textwidth]{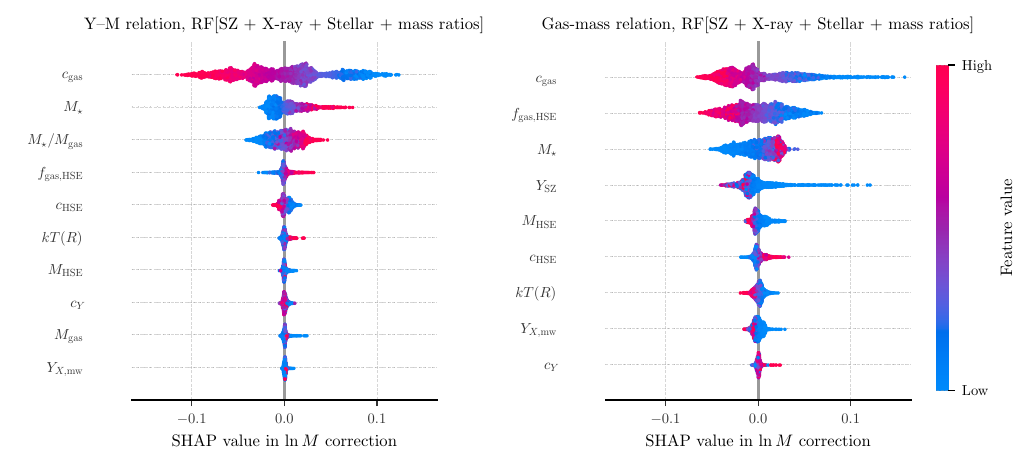}
\caption{\textbf{TreeSHAP feature attributions for the broad random-forest (RF) corrections to the Y--M (left) and gas-mass (right) relations.} Each point is a training halo, with SHAP values computed from the out-of-fold predictions of the 5$\times$5 CV. The horizontal position gives the feature's additive contribution to the predicted $\ln M$ correction, and the color gives the feature's value relative to its range. Features are sorted by mean absolute SHAP value. The gas concentration ranks first for both relations, and high concentrations lower the predicted mass.}
\label{fig:shap}
\end{figure*}

Figure~\ref{fig:shap} shows the TreeSHAP attributions of the broad RF correction to each relation, which guide our choice of inputs for the equation search. Each RF uses the SZ + X-ray + Stellar + mass ratios features, read within the proxy-defined aperture, after the base-specific exclusions of Section~\ref{sec:features}: the Y--M RF excludes $\Ysz$, and the gas-mass RF excludes $\Mgas$ and $M_\star/\Mgas$. The gas concentration has the largest mean absolute SHAP value for both relations, followed by the stellar mass and the mass ratios, consistent with the information gains in the screen. Because correlated inputs share information, a low rank does not mean that a feature carries no information. For Y--M, we dropped the two lowest-ranked inputs, $\Mgas$ and $Y_{X,\rm mw}$: the stellar-to-gas mass ratio, which also carries the gas-mass information, ranks above $\Mgas$, and $Y_{X,\rm mw}$ largely repeats the thermal-energy information in $\Ysz$ (Section~\ref{sec:observables}). For gas mass, we dropped the lowest-ranked input, $c_Y$. We then removed the remaining integrated observables, $\Mhse$ from both pools and $\Ysz$ from the gas-mass pool, which gives the reduced feature sets in Table~\ref{tab:features}. 

\subsection{Symbolic regression equation fronts}
\label{sec:fronts}
\begin{figure*}
\centering
\includegraphics[width=.98\textwidth]{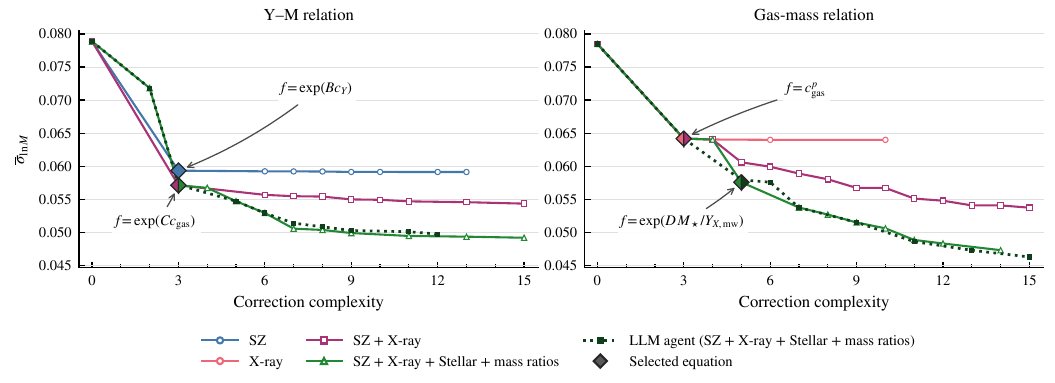}
\caption{\textbf{Scatter--complexity fronts of the PySR and large language model (LLM) agent equation searches in each observational regime.} Each point is the lowest CV scatter, $\overline\sigma_{\ln M}$, found at a given correction complexity. PySR fronts (solid) are pooled over three seeds; the agent (dotted dark green) was run once, on the SZ + X-ray + Stellar + mass ratios features only. We rescore both fronts with the same fixed-slope 5$\times$5 CV, so the vertical axis shows out-of-fold scatter rather than PySR's in-sample search loss. Diamonds mark the equation that equation~\eqref{eq:selection} selects in each regime; split colors mark an equation selected in more than one regime or by both methods. For both relations, a single complexity-3 term gives most of the scatter reduction available along the fronts.}
\label{fig:front-regimes}
\end{figure*}

Figure~\ref{fig:front-regimes} compares the PySR equation fronts on the reduced base-specific feature sets, pooled over three seeds. In each observational regime, we select one equation with the marginal-improvement score of equation~\eqref{eq:selection}. For Y--M, the SZ-only secondary feature yields $f=\exp(Bc_Y)$ at complexity 3 and CV scatter 0.0593. In the SZ + X-ray regime, the score selects $f=\exp(Cc_{\rm gas})$, also at complexity 3, with CV scatter 0.0571. The final SZ + X-ray + stellar + mass ratios regime recommends the same gas-concentration correction, so adding stellar information does not change the recommended analytic correction. In each of the three independent PySR runs for these regimes, the same correction lies on the Pareto front and is selected by equation~\eqref{eq:selection}. 

For gas mass, the X-ray and SZ + X-ray fronts both recommend $f=c_{\rm gas}^{p}$ at complexity 3, with CV scatter 0.0642. The broad joint recommendation is the stellar-to-thermal exponential, $f=\exp(DM_\star/Y_{X,\mathrm{mw}})$, with CV scatter 0.0576 and complexity 5. The $M_\star/Y_{X,\mathrm{mw}}$ combination appears on the fronts of all three seeds: two in affine form and one in exponential form. Thus, this feature combination is more repeatable than the precise exponential family (Appendix~\ref{app:seeds}). 

For each reduced base-specific feature set, we ran a matched-input RF reference model. For the Y--M relation, models have CV scatter values of 0.0623, 0.0536, and 0.0493 across SZ, SZ + X-ray, and joint regimes. For the gas-mass relation, CV scatter values are 0.0685, 0.0537, and 0.0486. In the X-ray regime, the corrected gas-mass relation (0.0642) outperforms its matched RF model, so the RF is a flexible reference rather than an upper bound on the available information.

\subsection{Agent equation fronts}
\label{sec:agent-results}
Figure~\ref{fig:front-regimes} also shows the LLM agent front (dotted dark green), run only on the SZ + X-ray + Stellar + mass ratios regime. For the Y--M relation, the agent recommends the affine complexity-3 correction $1.55-c_{\rm gas}$, with CV scatter 0.0572, $8\times10^{-5}$ above the PySR exponential, so the joint recommendation from the union of the two fronts is the PySR form. For gas mass, the agent recovers both PySR-recommended corrections and recommends the same stellar-to-thermal exponential, $f=\exp(DM_\star/Y_{X,\mathrm{mw}})$, with CV scatter 0.0576. At higher complexity, the agent reaches CV scatters of 0.0498 (complexity 12) for Y--M and 0.0463 (complexity 15) for gas mass, against 0.0492 and 0.0473 for the pooled PySR fronts (complexities 15 and 14), close to the matched-input RF references (0.0493 and 0.0486). The two proposal mechanisms therefore recover the same useful combinations of features, and these runs do not show either to be better. In cross-validation, a single complexity-3 correction already closes 74\% of the scatter difference between the fixed-slope Y--M relation (0.0789) and its matched-input RF, and the stellar-to-thermal correction closes 70\% of the corresponding difference for gas mass (0.0785 to 0.0486). Both agent runs recorded only five front improvements over their final 40 sessions. 

\subsection{Final equations and evaluation}
\label{sec:prescriptions}

Table~\ref{tab:coefficients} gives the seven calibrated proxies, the two uncorrected relations and five corrections, each written as a power law in its base observable times a correction $F$: $\widehat M/M_0=a\,E(z)^{-2/5}(Y/Y_0)^{\alpha}F$ or $\widehat M/M_0=a\,(M_{\rm gas}/M_{\rm gas,0})^{\beta}F$, with $M_0=10^{14}\,{\rm M}_\odot$, $M_{\rm gas,0}=10^{13}\,{\rm M}_\odot$, and $Y_0=10^{-5}\,{\rm Mpc}^2$. All inputs are measured within the proxy-defined apertures of equation~\eqref{eq:radius}, whose normalizations are $\ln A_{{\rm ref},Y}=40.151$ and $\ln A_{{\rm ref},g}=1.985$ for $M_{200c}$ in ${\rm M}_\odot$ and $Y$ in Mpc$^2$ (equation~\ref{eq:refcal}). The coefficient $D$ is in keV for $M_\star$ in ${\rm M}_\odot$ and $Y_{X,\mathrm{mw}}$ in ${\rm M}_\odot\,$keV, and the other constants are dimensionless. The calibration sample spans $1.5\times10^{14}<M_{200c}/{\rm M}_\odot<2.3\times10^{15}$ at $z=0$ and 0.5, and we have not tested the proxies outside this range. 

\begin{table*}
\centering
\caption{\textbf{Calibrated mass proxies.} For each base relation, the first row gives the uncorrected relation and the following rows its analytic corrections; the first column gives the data needed to measure the inputs. We calibrate all constants on the 2742 training halos, with the inputs measured within the fixed proxy-defined aperture, and use the pivots $M_0=10^{14}\,{\rm M}_\odot$, $M_{\rm gas,0}=10^{13}\,{\rm M}_\odot$, and $Y_0=10^{-5}\,{\rm Mpc}^2$. Uncertainties are 16th--84th percentile half-widths from 4000 bootstrap refits of the training set (Section~\ref{sec:final}). All three concentration coefficients are negative, so a more concentrated cluster is assigned a lower mass at a fixed base observable. Appendix~\ref{app:fixed} gives the constants with the slope fixed at its self-similar value.}
\label{tab:coefficients}
\setlength{\tabcolsep}{4pt}
\begin{tabular}{llrrr}
\toprule
Regime & Estimator form, $\widehat M/M_0=\ldots$ & $a$ & $\alpha$ or $\beta$ & Coefficient\\
\midrule
SZ & $a\,E(z)^{-2/5}(Y/Y_0)^{\alpha}$ & $2.739\pm0.004$ & $0.587\pm0.002$ & ---\\
SZ & $a\,E(z)^{-2/5}(Y/Y_0)^{\alpha}\,e^{Bc_Y}$ & $3.92\pm0.04$ & $0.6057\pm0.0017$ & $B=-0.620\pm0.015$\\
SZ + X-ray & $a\,E(z)^{-2/5}(Y/Y_0)^{\alpha}\,e^{Cc_{\rm gas}}$ & $4.23\pm0.04$ & $0.6234\pm0.0016$ & $C=-0.942\pm0.020$\\
\midrule
X-ray & $a\,(M_{\rm gas}/M_{\rm gas,0})^{\beta}$ & $0.802\pm0.003$ & $0.922\pm0.003$ & ---\\
X-ray & $a\,(M_{\rm gas}/M_{\rm gas,0})^{\beta}\,c_{\rm gas}^{p}$ & $0.634\pm0.006$ & $0.954\pm0.003$ & $p=-0.248\pm0.010$\\
\begin{tabular}[c]{@{}l@{}}SZ + X-ray\\+ Stellar\end{tabular} & $a\,(M_{\rm gas}/M_{\rm gas,0})^{\beta}\,e^{DM_\star/Y_{X,\mathrm{mw}}}$ & $0.539\pm0.006$ & $1.063\pm0.004$ & $D=3.73\pm0.11$\,keV\\
\begin{tabular}[c]{@{}l@{}}SZ + X-ray\\+ Stellar\end{tabular} & $a\,(M_{\rm gas}/M_{\rm gas,0})^{\beta}\,(M_\star/M_{\rm gas})^{S}$ & $1.574\pm0.024$ & $0.985\pm0.002$ & $S=0.326\pm0.007$\\
\bottomrule
\end{tabular}
\end{table*}

Each of the seven proxies is substantially more precise than the hydrostatic baseline, which has evaluation scatter $\sigln=0.190$ (Table~\ref{tab:evaluation}). The uncorrected Y--M and gas-mass relations already reduce this scatter by 60 and 61\%, respectively, the five analytic corrections by 65--72\%, and the matched-input RF models by 75 and 73\%.

For the free-slope forms, the gas-concentration correction to the Y--M relation has the smallest aggregate scatter among the analytic Y--M proxies, with $\sigln=0.0563$, a 25.6\% scatter reduction from the free-slope uncorrected relation's 0.0757. The pressure-concentration alternative has scatter 0.0598, a 21.0\% reduction. Relative to the pressure-concentration correction, the gas-concentration correction produces a lower scatter by 5.8\%, with paired 16th--84th interval $[4.7,7.0]$\%.

For gas mass, the free-slope relation has scatter 0.0734 (Table~\ref{tab:evaluation}). Its gas-concentration correction has scatter 0.0667, a 9.0\% reduction, and the stellar-to-gas correction reaches 0.0533, a 27.3\% reduction and 20.1\% below the gas-concentration form (paired 16th--84th interval $[18.0,22.3]$\%). This correction is the term selected by the search without its temperature: removing the temperature lowers the cross-validation scatter from 0.0576 to 0.0501 ($t_{\rm corr}=9.3$) and the evaluation scatter from 0.0604 to 0.0533. Exponential and baryon-mass forms of the same complexity give comparable scatters (Appendix~\ref{app:forms}). Written in the two masses, the stellar-to-gas form is $\widehat M\propto M_{\rm gas}^{\beta-S}M_\star^{S}=M_{\rm gas}^{0.66}M_\star^{0.33}$. Its free slope, $\beta=0.985\pm0.002$, is close to the self-similar value, against 0.922 for the uncorrected relation and 0.954 for the gas-concentration form (Table~\ref{tab:coefficients}), so fixing the slope at 1 leaves its scatter almost unchanged (0.0534; Appendix~\ref{app:fixed}). The matched-input RF reference did not receive $M_\star/M_{\rm gas}$ (Section~\ref{sec:final}); with it, the RF scatter falls from 0.0515 to 0.0465, 13\% below that of the stellar-to-gas form.

\begin{figure}
\centering
\includegraphics[width=.98\columnwidth]{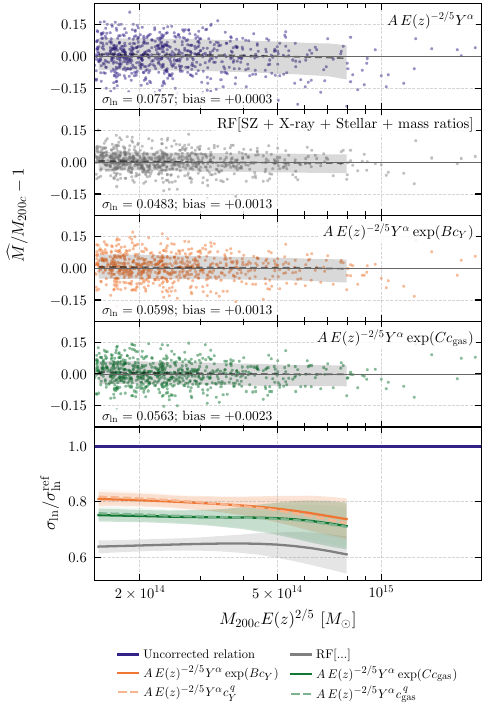}
\caption{\textbf{Evaluation residuals and relative scatter of the Y--M mass proxies.} The upper panels show the residuals $\widehat M/M_{200c}-1$ of the 688 evaluation halos for, from top, the uncorrected relation, the matched-input RF model (inputs in Table~\ref{tab:features}), and the $c_Y$ and $c_{\rm gas}$ exponential corrections. The horizontal axis is $M_{200c}E(z)^{2/5}$. Dashed black lines are weighted medians, and gray envelopes enclose the 16th--84th percentiles of the halos. The bottom panel shows the log scatter of each proxy divided by that of the free-slope uncorrected relation, with power-law forms dashed; colored bands are paired pointwise 16th--84th percentile intervals from 1000 snapshot-stratified bootstrap draws. The curves span the kernel centers, from the 21st least to the 21st most massive halo. Across the mass range, the $c_{\rm gas}$ and $c_Y$ corrections reduce the scatter by about 25\% and 20\%, compared with about 35\% for the RF, and each power-law form matches its exponential within the bands.}
\label{fig:scatter-y}
\end{figure}

The bottom panel of Fig.~\ref{fig:scatter-y} also shows the two power-law comparison forms (dashed). Their scatter ratios closely follow those of the selected exponentials across the mass range; Section~\ref{sec:wadekar} compares the two forms quantitatively.

The corrections are weaker at $z=0.5$ than at $z=0$ (Table~\ref{tab:snapshot}). On the evaluation set, the pressure- and gas-concentration corrections reduce the Y--M scatter by 26 and 31\% at $z=0$ but by 14 and 17\% at $z=0.5$, and the gas-concentration, stellar-to-thermal, and stellar-to-gas corrections reduce the gas-mass scatter by 15, 23, and 33\% at $z=0$ but by $-2$, 6, and 18\% at $z=0.5$. The uncorrected relations are not noisier at $z=0.5$ (Y--M 0.074 against 0.076, gas mass 0.072 against 0.073), so the weakening lies in the corrections: the pressure-concentration, gas-concentration, and stellar-to-gas corrections remove 53--58\% as much variance at $z=0.5$ as at $z=0$. Neither a refit on the $z=0.5$ training halos alone nor a reweighting to matched mass distributions removes this weakening, and re-optimizing the concentration apertures at $z=0.5$ changes the Y--M scatter ratios by less than 0.01 (Appendix~\ref{app:redshift}).

\begin{table*}
\centering
\caption{\textbf{Scatter and bias of the mass proxies on the 688 evaluation halos.} The hydrostatic baseline comes first, followed by the Y--M and gas-mass proxies; $\sigln$ and $b_{\ln}$ are the standard deviation and mean of $\ln(\widehat M/M_{200c})$ (equation~\ref{eq:metrics}). The analytic forms have a free slope (Appendix~\ref{app:fixed} gives self-similar slopes), the hydrostatic mass has a free amplitude and unit slope, and the RF models use self-similar base slopes and the joint inputs of Table~\ref{tab:features}. Super- and subscripts give the offsets of the 84th and 16th percentiles from the point estimate, over 4000 bootstrap draws within each snapshot, without refitting. Reductions, $1-\sigln/\sigln^{\rm ref}$, are relative to the uncorrected relation of the same base, with the same slope convention, or to the hydrostatic baseline. The $c_{\rm gas}$-corrected Y--M and stellar-to-gas proxies reduce the scatter by 26 and 27\%, compared with 37--38\% for the RF models, and every integrated proxy has at least 60\% less scatter than the hydrostatic mass.}
\label{tab:evaluation}
\small\setlength{\tabcolsep}{4pt}
\renewcommand{\arraystretch}{1.15}
\begin{tabular}{llrrrr}
\toprule
& & & & \multicolumn{2}{c}{Reduction (\%) vs} \\
\cmidrule(lr){5-6}
Regime & Estimator form, $\widehat M\propto\ldots$ & $\sigma_{\ln}$ & $b_{\ln}$ & uncorrected & HSE \\
\midrule
SZ + X-ray & $M_{\rm HSE}$ & $0.1899^{+0.0083}_{-0.0094}$ & $-0.0029$ & --- & --- \\
\midrule
SZ & $E(z)^{-2/5}Y^\alpha$ & $0.0757^{+0.0021}_{-0.0023}$ & $+0.0003$ & --- & $60.1^{+1.6}_{-1.8}$ \\
SZ & $E(z)^{-2/5}Y^\alpha e^{Bc_Y}$ & $0.0598^{+0.0021}_{-0.0023}$ & $+0.0013$ & $21.0^{+2.6}_{-2.6}$ & $68.5^{+1.7}_{-1.9}$ \\
SZ + X-ray & $E(z)^{-2/5}Y^\alpha e^{Cc_{\rm gas}}$ & $0.0563^{+0.0022}_{-0.0024}$ & $+0.0023$ & $25.6^{+2.8}_{-2.9}$ & $70.3^{+1.7}_{-1.9}$ \\
SZ + X-ray + Stellar + mass ratios & $E(z)^{-2/5}Y^{\alpha}\,\mathrm{RF}[\ldots]$ & $0.0483^{+0.0018}_{-0.0021}$ & $+0.0013$ & $36.7^{+2.5}_{-2.4}$ & $74.6^{+1.5}_{-1.6}$ \\
\midrule
X-ray & $M_{\rm gas}^\beta$ & $0.0734^{+0.0031}_{-0.0033}$ & $-0.0030$ & --- & $61.4^{+2.2}_{-2.4}$ \\
X-ray & $M_{\rm gas}^\beta c_{\rm gas}^p$ & $0.0667^{+0.0038}_{-0.0041}$ & $-0.0018$ & $9.0^{+2.5}_{-2.3}$ & $64.9^{+2.5}_{-2.8}$ \\
SZ + X-ray + Stellar & $M_{\rm gas}^\beta e^{DM_\star/Y_{X,\mathrm{mw}}}$ & $0.0604^{+0.0041}_{-0.0047}$ & $-0.0024$ & $17.6^{+3.5}_{-3.0}$ & $68.2^{+2.6}_{-2.7}$ \\
SZ + X-ray + Stellar & $M_{\rm gas}^\beta (M_\star/M_{\rm gas})^{S}$ & $0.0533^{+0.0031}_{-0.0034}$ & $-0.0014$ & $27.3^{+2.3}_{-2.0}$ & $71.9^{+1.9}_{-2.0}$ \\
SZ + X-ray + Stellar + mass ratios & $M_{\rm gas}^\beta\,\mathrm{RF}[\ldots]$ & $0.0515^{+0.0035}_{-0.0038}$ & $-0.0014$ & $37.5^{+3.2}_{-2.9}$ & $72.9^{+2.2}_{-2.3}$ \\
\bottomrule
\end{tabular}
\end{table*}

The slope calibration matters particularly for the gas-mass-based proxies. With the slope fixed at 1, the uncorrected relation has scatter 0.0824, and the concentration-corrected form has scatter 0.0699, a 15.2\% reduction (Appendix~\ref{app:fixed}). When we instead fit the relation's slope, the concentration correction results in a scatter reduction of only 9.0\%.

\begin{figure}
\centering
\includegraphics[width=.98\columnwidth]{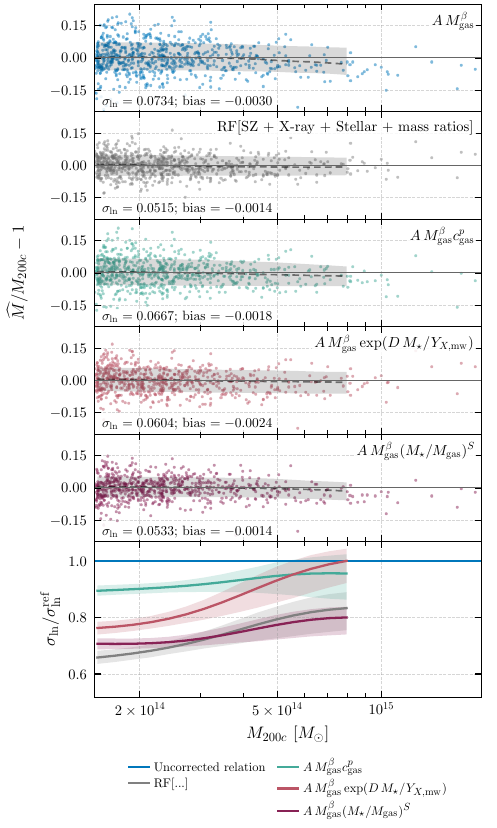}
\caption{\textbf{Same as Fig.~\ref{fig:scatter-y}, but for the gas-mass proxies.} From top, the panels show the uncorrected relation, the matched-input RF model, the $c_{\rm gas}$ power-law correction, the stellar-to-thermal exponential selected by the search, and the stellar-to-gas power law. The horizontal axis is $M_{200c}$. The stellar-to-gas power law reduces the scatter most, by about 30\% at low mass and 20\% at the high-mass end. The gain of the stellar-to-thermal exponential falls from about 25\% at low mass to nearly zero at the high-mass end, and the $c_{\rm gas}$ correction reduces the scatter by only 5--10\%.}
\label{fig:scatter-gas}
\end{figure}

\begin{figure*}
\centering
\includegraphics[width=.99\textwidth]{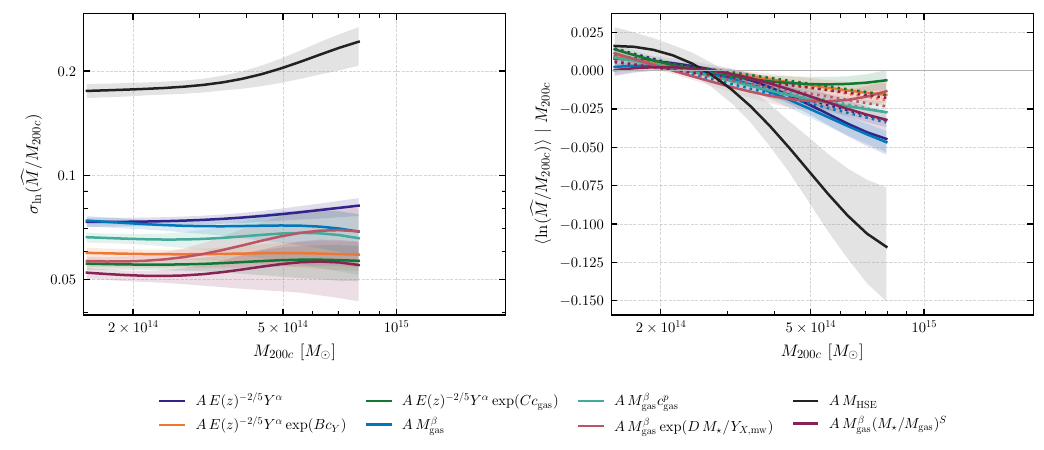}
\caption{\textbf{Scatter and bias of the analytic mass proxies and the hydrostatic baseline as a function of true mass, for the 688 evaluation halos.} \textbf{Left:} log scatter of $\widehat M/M_{200c}$, on a logarithmic vertical axis. \textbf{Right:} mean log residual, $\langle\ln(\widehat M/M_{200c})\,|\,M_{200c}\rangle$; dotted lines are the global inverse-prediction references discussed in Section~\ref{sec:bias}. Colored bands are pointwise 16th--84th percentile intervals from 1000 snapshot-stratified bootstrap draws. The curves span the kernel centers, as in Fig.~\ref{fig:scatter-y}. The hydrostatic masses have 2.5--3.6 times the scatter of the integrated proxies and are increasingly biased low at high mass. The smaller downward trend in the bias of the proxies is expected from calibrating at fixed observables (Section~\ref{sec:bias}).}
\label{fig:absolute}
\end{figure*}

Figures~\ref{fig:scatter-y} and \ref{fig:scatter-gas} depict the final evaluations for the Y--M and gas-mass proxies, respectively. Cluster scaling slopes and covariance can depend on mass and redshift, motivating local summaries to complement the global metrics in Table~\ref{tab:evaluation} \citep{Farahi2018,Farahi2022,Aljamal2025}. The Y--M figure shows scatter as a function of $\log_{10}[M_{200c}E(z)^{2/5}]$, following \citet{jaySR}, and the gas-mass figure as a function of $\log_{10}M_{200c}$. For these curves and those of Fig.~\ref{fig:absolute}, we use Kernel-Localized Linear Regression (KLLR) with a Gaussian width of 0.2 dex, following the massive-halo application of \citet{Aljamal2025}; Appendix~\ref{app:width} tests widths of 0.1--0.3 dex. As in \citet{Aljamal2025}, the kernel centers span the 21st least to the 21st most massive halo ($1.51\times10^{14}$ to $7.9\times10^{14}\,{\rm M}_\odot$ on the evaluation set), and every halo contributes to every center.

Figure~\ref{fig:absolute} compares all analytic mass predictions along the same true-mass coordinate. The scatter axis is logarithmic to accommodate the larger hydrostatic scatter. The accompanying bias panel shows the mean log mass prediction residual over the same true-mass coordinate. The stellar-to-gas estimator has the lowest scatter up to about $5\times10^{14}\,{\rm M}_\odot$, above which the Y--M gas-concentration-corrected estimator has comparable scatter, followed by the Y--M pressure-concentration-corrected estimator. The other gas-mass-based estimators produce higher-scatter mass estimates and are less uniform, particularly near the high-mass end.

\section{Discussion}
\label{sec:discussion}
Sections~\ref{sec:wadekar}--\ref{sec:observer} compare our equations with those of \citet{jaySR}, interpret them physically, and set out their observational requirements and validation; Section~\ref{sec:benchmarks} compares the proxies with the hydrostatic baseline and with other conventional thermal and gas proxies; Section~\ref{sec:transport} discusses how well our calibration transfers to other simulations, redshifts, and selections; Section~\ref{sec:methods-disc} compares the contributions of each discovery method; and Section~\ref{sec:radius-disc} addresses calibration conventions.

\subsection{Relation to the concentration correction of Wadekar et al.}
\label{sec:wadekar}

The principal result recovers the predictive role of gas concentration found by \citet{jaySR}. Their affine correction, $\widehat M\propto Y^{3/5}(1-a c_{\rm gas})$, is reported to improve the Y--M relation by 20--30\%. By comparison, our gas-concentration-corrected Y--M proxy gives a 25.6\% reduction on our evaluation set, with 16th--84th interval $[22.7,28.4]$\%. These percentages are not a matched statistical comparison, as their equation~(10) measures binned RMS log residuals about zero, and their Fig.~4 also uses a quartile width, whereas our headline statistic is a mean-subtracted aggregate log standard deviation. Their mass-weighted L1 loss, true radius inputs, TNG300 halo data, and redshift snapshots also differ from our equal-halo log-loss and proxy-defined-aperture procedure.

The fitted slope reported in \citet{jaySR} is $0.59\pm0.002$ for the uncorrected Y--M relation and $0.618\pm0.002$ with gas concentration. Our values, 0.587 and 0.623, differ from theirs by $-0.003$ and $+0.005$; without a common fit and sample, we cannot test whether these differences are significant. The comparison does, however, show that we recover the leading feature and its approximate gain in a larger, independent halo sample. 

Moreover, our gas-concentration correction is mathematically of the same form as their correction to first order in $c_{\rm gas}$. Writing both in $\ln M$,
\begin{gather}
  \ln(1-ac_{\rm gas})=-ac_{\rm gas}-\tfrac12a^2c_{\rm gas}^2-\cdots,\nonumber\\
  \ln\exp(Cc_{\rm gas})=Cc_{\rm gas},
\end{gather}
so the two corrections differ only at second and higher order in $c_{\rm gas}$. Matching the slopes at the training-set mean, $\bar c_{\rm gas}=0.46$, gives $C\simeq-a/(1-a\bar c_{\rm gas})$. Also, our agent search selects an affine correction $\approx1.55-c_{\rm gas}$, i.e.\ $a\approx0.65$, for which this relation gives $C\simeq-0.92$, within 10\% of our fitted values of $-0.83$ and $-0.94$ for fixed and free slopes (Table~\ref{tab:coefficients} and Appendix~\ref{app:fixed}). The agent made no web searches or fetches in either run (Appendix~\ref{app:agent}), but its language model may have been trained on text that includes \citet{jaySR}, so we cannot confirm that this agreement is independent of their result. Both forms, like the correction of \citet{jaySR}, assign a lower mass to a cluster with higher gas concentration at fixed integrated SZ signal, although the affine and exponential functions are not identical; Section~\ref{sec:physics} discusses the physical interpretation.

The same expansion extends to the power-law form conventional in multi-observable scaling relations, whose correction is linear in $\ln c$ rather than in $c$. Since $\ln c\simeq\ln\bar c+(c-\bar c)/\bar c$, a power law $c^{q}$ matches $\exp(Cc)$ near $\bar c$ when $q\simeq C\bar c$. Over the narrow observed range ($c_{\rm gas}$ 16th--84th percentiles 0.39--0.52; $c_Y$ 0.49--0.65), the calibrated exponents, $q=-0.41$ for $c_{\rm gas}$ and $q=-0.33$ for $c_Y$, are close to these first-order predictions, $C\bar c_{\rm gas}=-0.43$ and $B\bar c_Y=-0.36$, and on the evaluation set the exponentials have only 0.4 and 0.2\% lower scatter than the power laws, with paired 16th--84th intervals that include zero (Fig.~\ref{fig:scatter-y}). In cross-validation, the exponential's advantage passes our acceptance threshold for $c_Y$ ($t_{\rm corr}=4.9$) but not for $c_{\rm gas}$ ($t_{\rm corr}=2.1$). Our data therefore do not single out the affine, exponential, or power-law form within the sampled range. We retain the exponentials because the search selected them at equal complexity and because, like the affine correction of \citet{jaySR}, they are linear in the concentration itself. For the stellar-to-gas correction, by contrast, we deliver the power law, whose exponent is unchanged when all stellar masses are rescaled by a constant factor (Section~\ref{sec:final}).

\subsection{Physical interpretations}
\label{sec:physics}
For each of the three concentration-corrected models, the concentration coefficients are negative (Table~\ref{tab:coefficients}). This means that, at a fixed base observable, a cluster with more centrally concentrated pressure or gas will be assigned a lower mass. 

Several established mechanisms can produce this effect. The first is assembly history. In hydrodynamical simulations, recently merged clusters with rapid accretion have a lower $\Ysz$ signal at fixed mass because some of their energy is converted to gas dynamics. Adding back this kinetic contribution reduces the Y--M scatter by approximately 20--30\% \citep{Yu15}. Halo models primarily driven by assembly history are able to account for a substantial fraction of the Y--M scatter, and halos with high recent accretion rates have a suppressed SZ signal \citep{Green20}. Separately, late-forming halos have lower dark-matter concentrations \citep{Wechsler2002}. Lastly, morphologically disturbed clusters have shallower pressure profiles \citep{arnaud10}. Therefore, a concentration feature can probe dynamical state and assembly history.
 
The second physical mechanism is baryon physics within cluster cores. Core cooling raises the central gas density by more than it lowers the temperature, so the central pressure also rises, and a pressure concentration can trace this effect \citep{PetersonFabian2006,Hudson2010}. \citet{jaySR} find that core-excision yields a similar scatter reduction to the concentration correction, and associate higher $c_{\rm gas}$ with denser central gas from radiative cooling, which raises the enclosed SZ signal. This might also explain why gas-concentration corrections outperform pressure-concentration corrections, as indicated by the 25.6 versus 21.0\% scatter reductions and the higher SHAP rank of $c_{\rm gas}$ in Fig.~\ref{fig:shap}. REXCESS reports pressure profiles more uniform than density profiles \citep{arnaud10}, consistent with our concentration rankings. Our aperture scan, however, suggests that most of this information lies outside the core (Appendix~\ref{app:aperture}). For the gas-concentration-corrected Y--M relation, an inner radius inside the core ($0.05$--$0.1\widehat R_{\rm ref}$) gives scatter ratios of only 0.85--0.96, whereas a thin shell at $0.60$--$0.65\widehat R_{\rm ref}$, which approximates the logarithmic gas-density slope near $R_{500c}$, gives 0.735, close to the grid minimum of 0.698. This favors assembly history over core physics as the main source of the signal. It agrees with simulations in which the scatter of the SZ flux--mass relation correlates with halo concentration \citep{Shaw2008,Yang2010} and with the recent mass accretion rate, more strongly in the cluster outskirts \citep{Yu15,Green20}.

To identify the part of the Y--M scatter that the gas concentration corrects, we decompose the residuals at fixed mass. Since $Y\propto M_{\rm gas}T_{\rm mw}$, where $T_{\rm mw}$ is the gas-mass-weighted temperature within the aperture, the residual of $\ln Y$ about a per-snapshot linear fit on $\ln M_{200c}$ is the sum of the residuals of $\ln M_{\rm gas}$ and $\ln T_{\rm mw}$. Within the true $R_{200c}$, these residuals scatter by 0.113 in $\ln Y$, 0.052 in $\ln M_{\rm gas}$, and 0.081 in $\ln T_{\rm mw}$, and the gas and temperature residuals are positively correlated (correlation coefficient 0.42). The gas content therefore contributes 21\% of the variance of $\ln Y$ at fixed mass, the temperature 51\%, and their covariance 28\%. The gas concentration accounts for 48\% of the $\ln Y$ variance, 50\% of the temperature variance, and only 16\% of the gas-mass variance, so 74\% of the variance it removes from $\ln Y$ is thermal. At fixed mass, halos with higher $c_{\rm gas}$ are hotter, consistent with more centrally concentrated gas in a deeper potential. At the proxy-defined aperture, where the aperture feedback raises the gas-mass scatter (Section~\ref{sec:radius-disc}), the thermal share of the removed variance is 58\%.  

Another possible mechanism is AGN feedback, particularly for the gas-mass concentration correction. In Magneticum, earlier-forming clusters are gas-poor due to ejection from AGN feedback, and the gas fraction anticorrelates with dark-matter concentration \citep{Ragagnin2022}. The negative exponent $p$ in our proxy indicates that at fixed true mass, increasing gas mass should also mean increasing gas concentration. This is compatible with a feedback model that flattens the gas distribution. We could test this directly by checking whether MillenniumTNG halos with low $c_{\rm gas}$ have high AGN energy injection.

For a physical interpretation of the stellar-to-gas correction, we look to a different motivation. In Rhapsody-G, at fixed halo mass, hot-gas and stellar mass fractions are anticorrelated, and total baryon mass is thus a tighter proxy than either component alone \citep{Wu2015Rhapsody}. In 41 LoCuSS clusters, the same anticorrelation holds \citep{Farahi2019}. A cluster with a higher stellar-to-gas mass ratio than average at fixed halo mass would then be underpredicted by gas mass, consistent with the positive exponent of our stellar term. Our correction reads as a baryon plane, $\widehat M\propto M_{\rm gas}^{0.66}M_\star^{0.33}$ (Section~\ref{sec:prescriptions}). Stars are about a tenth of the baryons in our clusters (median $M_\star/M_{\rm gas}=0.10$) but carry a third of the weight, so stellar mass carries more mass information than its share of the baryons; accordingly, the plain baryon sum, $M_{\rm gas}+M_\star$, performs worse than the stellar-to-gas correction. The term also absorbs the mass dependence of the gas fraction: with it, the free slope rises from 0.922 to 0.985, as expected if the gas fraction rises and the stellar fraction falls with mass across the sample \citep{Vikhlinin2006,Gonzalez2013,Kravtsov2018}. Magneticum and XUCS also show the opposite association between gas fraction and richness \citep{Ragagnin2022}, so the mechanism remains open.

These interpretations are testable. Correlating $c_{\rm gas}$ and the residuals of the uncorrected relations with halo concentration, for example $M_{500c}/M_{200c}$ or $V_{\rm max}/V_{200c}$, and with the mass accretion rate from MillenniumTNG merger trees would show whether the correction traces the depth of the potential, recent accretion, or both. Because $c_{\rm gas}$ is measured at a single epoch, we expect it to capture only the part of the assembly-driven scatter that is imprinted on the present gas distribution. We provide our own correlation tests in Appendix~\ref{app:dependence}, where we correlate mass proxies with secondary features and show that the delivered equations remove the dominant concentration trend but some weaker correlations remain. A natural next step would be to test if those residual correlations correspond to assembly variables.

\subsection{Observational requirements, validation, and recommended proxy}
\label{sec:observer}
\label{sec:future}

The recovery of the gas-concentration-corrected Y--M proxy makes the relation a natural primary choice for observational validation. The full proxy, $E(z)^{-2/5}Y^\alpha\exp(Cc_{\rm gas})$, combines an integrated SZ signal with the radial gas concentration inferred from X-ray imaging. Furthermore, it has the lowest aggregate scatter of the corrections selected by the search, and only the stellar-to-gas form derived from them has lower scatter (Section~\ref{sec:prescriptions}); it also uses only a single structural quantity, $c_{\rm gas}$. It draws on the same SZ and X-ray data as a hydrostatic analysis, without requiring a pressure gradient, and has only 0.30 of the hydrostatic baseline's scatter. Moreover, its inputs, SZ pressure and X-ray density profiles, are already combined in established joint reconstructions (\citealt{Ruppin2018}; \mbox{\citealt{Keruzore2020}}; \citealt{Ettori2019XCOP}). On these grounds, we prioritize this proxy for observational validation. 

Our two other concentration-corrected proxies offer mass prediction under simpler observational regimes. For $E(z)^{-2/5}Y^\alpha\exp(Bc_Y)$, both the base relation and the correction term use SZ information exclusively. It reduces the scatter less than the gas-concentration correction (Section~\ref{sec:prescriptions}) but is useful when resolved SZ measurements are available and gas-density profiles are not. In contrast, $M_{\rm gas}^\beta c_{\rm gas}^p$ exclusively uses X-ray density reconstruction for its base relation and gas-concentration correction. The inner gas mass requires sufficient spatial resolution, while the outer measurement is dependent on high sensitivity to X-ray emission and background filtering. The gas-concentration-corrected Y--M proxy has these X-ray requirements plus an integrated SZ signal, and its scatter is 15.6\% lower than that of $M_{\rm gas}^\beta c_{\rm gas}^p$.

The stellar-to-gas proxy, $M_{\rm gas}^\beta(M_\star/M_{\rm gas})^{S}$, occupies a different regime. It needs an X-ray gas mass and a total stellar mass, but neither an SZ signal nor a temperature, and its scatter is the lowest of our analytic proxies, 20.1\% below that of $M_{\rm gas}^\beta c_{\rm gas}^p$ and 5.4\% below that of the gas-concentration-corrected Y--M proxy. Its cost is the stellar mass, the least precisely measured of our inputs. Observed stellar masses carry the membership and modelling uncertainties noted in Section~\ref{sec:observables}: per-cluster errors are 13--38\% for the satellites of nearby clusters \citep{Kravtsov2018} and 15--31\% for SPT clusters, whose stellar masses omit the intracluster light (ICL) \citep{Chiu2018}, and they are measured in projection within $R_{500c}$ (\mbox{\citealt{Chiu2018}}; \citealt{Akino2022}). A missing ICL fraction that is the same for every cluster changes only the amplitude of the power law, but its variation between clusters adds to the error. Such errors matter because the correction relies on the 16\% spread of $M_\star/M_{\rm gas}$ at fixed mass. When we add lognormal errors to our stellar masses, a 10\% error removes about 40\% of the variance reduction with fixed coefficients and a 15\% error removes nearly all of it, whereas recalibrating on data with 15\% errors keeps about half. Euclid imaging of the ICL in individual clusters \citep{Bellhouse2025} could reduce this error. This makes the form useful where complete stellar masses are available, while the concentration-corrected proxies remain the more economical choices for restricted data.

Resolved follow-up programs such as NIKA2 and MUSTANG-2 provide a natural next step to validate our analytic mass proxies with joint SZ/X-ray observations \citep{Perotto2024LPSZ,Romero2020MUSTANG}. NIKA2 has a resolution of about 18\,arcsec at 150\,GHz and a 6.5\,arcmin field of view \citep{Adam2018NIKA2,Perotto2020NIKA2}, and MUSTANG-2 has about 10\,arcsec at 90\,GHz and a 4.25\,arcmin field of view \citep{Romero2020MUSTANG}. Both can resolve the inner pressure profile for combination with X-ray density profiles, and wider-field SZ measurements can complement these maps, as envisaged for NIKA2 with Planck and ACT \citep{Keruzore2020}. Stacked Planck and SPT data already constrain the pressure profile to about $2.5\,R_{500c}$ \citep{MelinPratt2023}.

Our gas concentration can be measured from the deprojected gas-density profiles that deep X-ray programs already derive to $R_{500c}$ and beyond \citep{Vikhlinin2006,Ghirardini2019XCOP,CHEXMATE2021}. Taken within $R_{500c}\approx0.65R_{200c}$, the same ratio, $M_{\rm gas}(<0.5R_{500c})/M_{\rm gas}(<R_{500c})$, retains most of its information: in cross-validation, it reduces the Y--M scatter by 23\%, against 30\% for our standard pair, and the logarithmic slope of the enclosed gas mass at $R_{500c}$ reduces it by 27\%. The X-ray concentration that is routinely reported, the surface-brightness concentration $c_{\rm SB}$, the ratio of the emission within $0.15R_{500c}$ to that within $R_{500c}$ \citep{AndradeSantos2017} or within 40 and 400\,kpc \citep{Rossetti2017}, is a weaker substitute: it classifies cool cores, and its counterpart in our apertures, $(0.10,0.65)$, reduces the scatter by only 11\%, consistent with most of the signal lying outside the core (Section~\ref{sec:physics}). With fixed coefficients, a measurement error $\sigma(c_{\rm gas})$ adds $|C|\sigma(c_{\rm gas})$ in quadrature, so under our calibration $\sigma(c_{\rm gas})\lesssim0.02$ retains $\sim85$\% of the gain, while $\approx0.05$ removes it. Errors correlated with $Y$ through $\widehat R_{\rm ref}$ must be propagated jointly. Gas clumping is a further systematic on the observed $c_{\rm gas}$. It raises the density inferred from X-ray emission more in the outskirts than in the center \citep{NagaiLau2011,Zhuravleva2013}, with an observed correction of about $7\pm5\%$ at $R_{500c}$ \citep{Eckert2015}, so an uncorrected $c_{\rm gas}$ is biased low. Clumping also biases the pressure by about 3\% \citep{Khedekar2013} and the measured X-ray temperature by several percent near $R_{500c}$ \citep{Avestruz2016}, so quantities built from them, such as $Y_X$ and the hydrostatic mass, are affected as well.

Note that our target mass and apertures follow simulation convention rather than what observations can measure. We predict $M_{200c}$ from inputs measured within $\widehat R_{\rm ref}\approx R_{200c}$, whereas programs such as NIKA2 use $M_{500c}$ and $R_{500c}$ \citep{MoyerAnin2024,Planck2011XI,Pratt19}, and deep X-ray programs such as CHEX-MATE measure thermodynamic profiles to about $R_{500c}$ \citep{CHEXMATE2021}. In our aperture scan, most of the gain survives at smaller radii: with the outer radius at $0.65\widehat R_{\rm ref}$, close to $R_{500c}$ for typical concentrations, the best concentration apertures retain 88--89\% of the Y--M gains and all of the gas-mass gain (Appendix~\ref{app:aperture}). For Y--M, these best apertures are thin shells, $(0.60,0.65)$, which in effect measure the outer slope discussed above. Furthermore, the NIKA2 redshift range is $0.5<z<0.9$, extending beyond our $z=0$ and $0.5$ sample \citep{Perotto2024LPSZ,MunozEcheverria2023}. The next paragraph lists the recalibration that a program-specific validation would need.

Validating our proxies on observed clusters requires (i) recovering their inputs from mock observations that include projection, instrument response, and correlated errors propagated through joint profile draws, with concentration apertures chosen to balance information against inner resolution and outer sensitivity (Appendix~\ref{app:aperture}; \citealt{DiMascolo2025AtLAST}); (ii) recalibrating them to the conventions of the target program, such as $M_{500c}$ and $0.5<z<0.9$ for NIKA2 LPSZ \citep{Perotto2024LPSZ}, with a weak-lensing mass scale \citep{Mantz2016} and posterior masses from the forward model $P(\boldsymbol{O}\,|\,M,z)$ with an explicit halo mass function and selection \citep{Evrard2014,Hilton2021ACT}; (iii) comparing them with a spectroscopic $Y_X$ and with mock-observed hydrostatic masses \citep{Pop22a,Pop22b}; and (iv) testing their transport by refitting them in simulations with varied feedback \citep{jaySR,Braspenning2024} and over a wider redshift range, and checking whether the refitted coefficients track population properties such as the cool-core fraction (Section~\ref{sec:transport}).

\subsection{Comparison with the hydrostatic baseline and conventional proxies}
\label{sec:benchmarks}

The most direct comparison for resolved follow-up is with the hydrostatic baseline. The gas-concentration-corrected Y--M proxy uses SZ and X-ray data, similar to what the hydrostatic baseline requires, while the pressure-concentration form needs only resolved SZ. \citet{Iqbal2025} make a similar comparison in The Three Hundred simulations: a graph neural network trained on X-ray thermodynamic profiles recovers $M_{500c}$ with 0.026\,dex scatter, six times smaller than the 0.158\,dex of a hydrostatic analysis of the same profiles. For our proxies, the corresponding factor is 2.5--3.6 (Table~\ref{tab:evaluation}).

Comparison with the hydrostatic baseline requires addressing two important caveats. First, our hydrostatic masses are three-dimensional, noiseless, and unprojected, without the spectroscopic-temperature bias that increases mock-observed hydrostatic bias and scatter \citep{Barnes2021,Pop22b}. The corrected proxies are idealized in the same way, but because the hydrostatic estimate depends on a pressure gradient that amplifies measurement noise, we expect observational noise to widen the gap rather than close it. Second, the calibration requirements differ: the hydrostatic mass needs only an amplitude, $(1-b)$, whereas the corrected relations need an external amplitude and slope, which can themselves be calibrated on hydrostatic or lensing masses, as in Planck and ACT \citep{Planck2014XX,Hilton2021ACT}. Note also that we reconstruct the hydrostatic masses near $R_{200c}$, whereas observational analyses usually work at $R_{500c}$, where non-thermal pressure support is smaller. Simulations nevertheless find a hydrostatic scatter of 0.15--0.21 at $R_{500c}$ \citep{Kay2024}, comparable to our 0.19 (Appendix~\ref{app:hse}), so we expect the comparison to hold there. The hydrostatic masses are also more biased low at higher mass: their mean log residual falls by 0.15 per dex in $M_{200c}$ (Fig.~\ref{fig:absolute}). Because the hydrostatic calibration fits only an amplitude, this trend is not the conditioning effect of Section~\ref{sec:bias}; we expect it to reflect the larger non-thermal pressure support in more massive clusters, which formed more recently and are still accreting rapidly \citep{Nelson14a,Shi15}. 

The conventional $Y_X$ relation is a similarly low-scatter proxy, with $\sim$5--7\% scatter in $M_{500c}$ in simulations \citep{Kravtsov06,Arnaud2007,Fabjan2011}. In the free-slope fits of \citet[table~2]{Kravtsov06}, mock-Chandra $Y_X$ and spherical $Y_{\rm SZ}$ give mass scatters of about 0.07 and gas mass 0.11, and fixing the slopes at their self-similar values raises all three, the gas-mass scatter most (to 0.14). \citet{Fabjan2011} find a smaller log mass scatter for gas mass ($\sim$0.04--0.06) but a $Y_X$ relation more robust to changes in gas physics. Because these studies use $M_{500c}$, true or mock-observed apertures, and different halo populations, their scatters cannot be compared directly with ours. 

Our $Y_{X,\mathrm{mw}}$ uses a gas-mass-weighted temperature, which responds differently to thermal structure than a spectroscopic-like one \citep{Mazzotta2004,Nagai07a}, so it is not a conventional $Y_X$ benchmark (Section~\ref{sec:observables}). A direct comparison with a conventional $Y_X$, using synthetic spectra as in \citet{Pop22a,Pop22b}, is one of the requirements for validation set out in Section~\ref{sec:future}.

Such differences in convention also change how proxies rank against each other. Comparing the forward scatter divided by the slope, \citet{Aljamal2025} find that $Y_{\rm SZ}$ performs best at group and low-cluster masses, while gas mass becomes more competitive near $10^{15}\,{\rm M}_\odot$. Our ranking, in which the corrected Y--M proxies have lower scatter than the corrected gas-mass proxies (Table~\ref{tab:evaluation}), should be read in the same way: it holds for our inverse calibration, proxy-defined apertures, and intrinsic profiles, and for a sample in which 99\% of the halos lie below $10^{15}\,{\rm M}_\odot$.

\subsection{Model transport and generalizability}
\label{sec:transport}

Our calibration is specific to the MillenniumTNG galaxy-formation model, a variant of IllustrisTNG without magnetic fields, which changes the efficiency of its kinetic AGN feedback \citep{MTNGClusters}. The gas-fraction relation is much tighter than observed and only $\sim8$\% of clusters are cool-core \citep{MTNGClusters}, so the gas-mass scatter is likely optimistic for real clusters. For comparison, the thermodynamic profiles of 92 SZ-selected clusters at $0.08<z<1.13$ show an intrinsic scatter with a minimum of 20\% or less at 0.2--0.8\,$R_{500c}$ and a cool-core fraction near 28\% \citep{Baraldi2026}. Our proxy forms may transfer more readily than the calibrated coefficients. \citet{jaySR} applied their concentration-corrected Y--M proxy to the CAMELS-TNG and CAMELS-SIMBA suites with varied feedback and cosmology, and found improved scatter in both, but with a different coefficient for the SIMBA suite. In FLAMINGO, kinetic jet feedback calibrated to the same gas fraction as thermal feedback produces less dense, hotter cores \citep{Braspenning2024}, and more generally, feedback and redshift change the gas-density slopes and their scatter, and hence the inner-to-outer contrast that $c_{\rm gas}$ measures \citep{LeBrun2017,Truong2018,Fabjan2011}. For the X-ray luminosity--mass relation, FLAMINGO and TNG300 with TNG-Cluster share the same strongest secondary correlates, but in FLAMINGO these correlations weaken with stronger feedback and at higher redshift \citep{Braspenning2025}. 

Our two snapshots already indicate limits to transport across redshift (Appendix~\ref{app:redshift}). The scatter reductions of the concentration corrections are weaker at $z=0.5$ (14--17\% for Y--M, against 26--31\% at $z=0$; Section~\ref{sec:prescriptions}), and the gas-concentration-corrected gas-mass proxy has no aggregate scatter advantage over its uncorrected relation at this snapshot. The uncorrected relations have similar scatter at the two snapshots, whereas the pressure-concentration, gas-concentration, and stellar-to-gas corrections each remove 53--58\% as much variance at $z=0.5$ as at $z=0$. That three terms built from pressure structure, gas structure, and baryon partition weaken by the same fraction suggests a common cause: at $z=0.5$, a smaller part of the scatter is tied to the radial structure and baryon content that these terms measure. A declining cool-core fraction \citep{Santos2010} would affect mainly the concentration terms, whereas a larger contribution from recent accretion, which raises the assembly-driven Y--M scatter at higher redshift \citep{Green20} and may leave less trace in single-epoch structure, could affect all three. Our two snapshots cannot separate these causes, but our diagnostics indicate that future observational validations would benefit from a redshift-resolved calibration.

Selection effects also limit model generalizability. Our sample is selected by mass, which does not reflect the observable-dependent selection effects of surveys. Cool cores are over-represented in X-ray flux-limited samples relative to SZ-selected samples \citep{Eckert2011,AndradeSantos2017,Rossetti2017}. X-ray samples also under-represent gas-poor clusters with lower surface brightness \citep{Ragagnin2022}. For SZ-selected samples, disturbed systems are over-represented \citep{Lovisari2017}. For observational validation, the natural framework is a forward model of the joint observable distribution with an explicit selection function.

\subsection{Discovery method contribution comparison}
\label{sec:methods-disc}

LLM agents can enter equation discovery as operators inside an evolutionary search \citep{RomeraParedes2024,Grayeli2024LaSR,Novikov2025AlphaEvolve}, as proposers of equations for external fitting \citep{Shojaee2025LLMSR}, or as tool-using analysts \citep{Xia2026SRScientist,Xu2025CMBAgent,Sun2025Mephisto}. Ours proposes analytic expressions for external scoring, with sandboxed calculations and access to the literature, so our comparison asks whether such an agent can reach parts of the accuracy--complexity plane that an evolutionary search cannot, on identical scalar inputs and scoring. At low complexity it does not: both methods recover the same concentration corrections and stellar-to-thermal term, which supports the robustness of these forms but shows neither method to be superior, and at higher complexity their CV scatters agree to within 0.001 (Section~\ref{sec:agent-results}).

Our problem favours evolutionary search. It has only seven secondary features for the Y--M relation and six for gas mass (Table~\ref{tab:features}), dominated by one monotonic feature, the gas concentration (Fig.~\ref{fig:shap}), and single compact terms close 70--74\% of the gap to the matched-input RF, so the fronts saturate early (Section~\ref{sec:agent-results}). In this regime, the strengths of an agent, such as irregular operators, multi-step reasoning, and physical reasoning, offer little advantage. Richer inputs can carry more information: measuring the gas concentration over a different region of the profile lowers the CV scatter of the gas-concentration-corrected gas-mass proxy from 0.0611 to 0.0582 (Appendix~\ref{app:aperture}). Machine-learning methods already extract mass information from mock X-ray images and SZ maps \citep{Ntampaka19,Ferragamo2023}, and an agent could use such tools to construct informative features and then propose compact expressions in them, which PySR cannot do. Testing this advantage requires repeated runs, literature-access ablations, and matched resource budgets \citep{LaCava2021SRBench}.

\subsection{Calibration conventions: apertures and mass-dependent bias}
\label{sec:radius-disc}
\label{sec:bias}
The scatters and their reductions depend on two calibration conventions: the aperture within which the inputs are measured, and the conditioning direction in which each estimator is fitted. We measured every input within a proxy-defined aperture (Section~\ref{sec:aperture}), as X-ray and SZ analyses do with iterative proxy radii \citep{Kravtsov06,arnaud10,Planck2011XI} and hydrostatic reconstructions do with overdensity radii inferred from the profiles \citep{Ettori2019XCOP}. An observational validation should therefore propagate radius, deprojection, and shared map errors together. The gain also depends on the inner and outer concentration apertures (Appendix~\ref{app:aperture}); our equations use the standard pair, and the measurement cost of other pairs remains to be tested with observations.

Measuring the inputs within an estimated aperture also raises the scatter (Table~\ref{tab:true-radius} in Appendix~\ref{app:hse}). Within the true $R_{200c}$, the uncorrected Y--M, uncorrected gas-mass, and hydrostatic scatters are smaller by factors of 1.13, 1.40, and 1.54. These factors follow from feedback between an estimate and its aperture (Appendix~\ref{app:hse}): a halo whose observable scatters high receives a larger aperture, within which the observable is higher again. The gap between the proxies and the hydrostatic baseline therefore depends on the aperture convention: the hydrostatic scatter is 2.5--3.6 times that of each proxy at the estimated radii and 1.8--3.1 times at the true radius. Note that the true-radius hydrostatic mass is also fitted over a different window, $0.10$--$1.20\,R_{200c}$ (Fig.~\ref{fig:profiles}), and that the true-radius proxies also gain because $M_{\rm gas}(<R_{200c})\approx f_{\rm gas}M_{200c}$ when $R_{200c}$ is known.

The second calibration convention is the conditioning direction. Since each estimator is calibrated by minimizing the squared residuals in $\ln M$ at fixed observables, the values approximate the conditional mean $\langle\ln M\,|\,\boldsymbol{O}\rangle$ of the calibration population. This is the inverse regression, opposite the forward relation $P(\boldsymbol{O}\,|\,M,z)$ used to build population models \citep{Evrard2014}. In Fig.~\ref{fig:absolute}, the scatter panel measures precision about the local mean relation, whereas the bias panel shows the true-mass-conditioned mean residual, $\langle\ln(\widehat M/M_{200c})\,|\,M_{200c}\rangle$. An inverse regression with intrinsic scatter leads to biased predictions that overpredict low-mass halos and underpredict high-mass ones, pulling predictions toward the center.
The size of this trend, the change in mean residual per unit log true mass, is approximately the ratio of the conditional to the population variance of log mass, so a scatter reduction flattens the trend but does not remove it. We provide the global least-squares inverse-prediction expectation (dotted lines) for the fitted analytic forms, indicating how much each residual slope is attributable to conditioning direction. The hydrostatic calibration fits only an amplitude, so it is not one of these inverse regressions and has no reference line.

The offset depends on the target population. Surveys generally convolve the forward relation with the halo mass function \citep{Evrard2014} and the survey selection function \citep[e.g.][]{Mantz2016,Bocquet2024SPT} to obtain the mean mass at fixed observables. This differs from our mass-limited calibration, and we defer posterior mass inference to future observational validation \citep[e.g.][]{Hilton2021ACT,Mantz2016}.

Note also that our sample is selected on true mass. Near the cut at $1.48\times10^{14}\,{\rm M}_\odot$, halos whose mass lies below the cut are missing at every value of the observable, so we expect the inverse relation to overestimate the mean mass for observables typical of halos near the threshold. This would add to the overprediction of low-mass halos in Fig.~\ref{fig:absolute}. A forward fit of the observables on mass is not biased by a cut in mass. We leave calibration on an observable-selected sample, which requires halos below our mass limit, to future work.

\section{Conclusions}
\label{sec:conclusions}

Building on the concentration-corrected Y--M relation of \citet{jaySR}, we searched for compact corrections to the Y--M and gas-mass relations in 3430 massive MillenniumTNG halos at $z=0$ and 0.5, and compared the resulting proxies with a calibrated hydrostatic baseline. 

Our principal equations are the concentration-corrected forms $E(z)^{-2/5}Y^\alpha\exp(Bc_Y)$, $E(z)^{-2/5}Y^\alpha\exp(Cc_{\rm gas})$, and $M_{\rm gas}^{\beta}c_{\rm gas}^p$, as well as the stellar-to-gas form $M_{\rm gas}^{\beta}(M_\star/M_{\rm gas})^{S}$, each requiring a different combination of SZ, X-ray, and stellar data. We calibrate each equation on the full training set, with all of its inputs measured within an aperture estimated from its own uncorrected relation rather than the true $R_{200c}$. We fit both the amplitude and the slope of each principal equation (Tables~\ref{tab:coefficients} and \ref{tab:evaluation}) and report fixed-slope results for comparison in Appendix~\ref{app:fixed}. 
 
On 688 held-out evaluation halos, the pressure-concentration correction reduces the Y--M log-mass scatter from 7.6 to 6.0\%, and the gas-concentration correction reduces it to 5.6\%, reductions of 21 and 26\%. The gas-concentration and stellar-to-gas corrections reduce the gas-mass scatter from 7.3 to 6.7 and 5.3\%, reductions of 9 and 27\%, at different observational cost. Matched-input RF models have lower scatter still (4.8 and 5.2\%). All of these proxies are far more precise than the hydrostatic baseline, with 19\% scatter: the uncorrected relations already reduce its scatter by about 60\%, and the analytic corrections by 65--72\%.

Our gas-concentration-corrected Y--M proxy recovers the gas-concentration dependence found by \citet{jaySR}, with the same sign and a comparable 20--30\% improvement, although different losses, apertures, and statistics prevent a direct numerical comparison. On the evaluation set, power laws in $c_Y$ and $c_{\rm gas}$ have 0.2 and 0.4\% higher scatter than the selected exponentials, consistent with the two forms agreeing to first order in the concentration. 

PySR and the LLM agent select the same leading corrections. These corrections reduce the scatter by 9--26\%, and a single compact term closes 70--74\% of the CV scatter difference between each uncorrected relation and its matched-input RF. With only six or seven scalar inputs, dominated by one concentration feature, more complex expressions add little (Section~\ref{sec:methods-disc}). 

The selected equations and their calibrated coefficients are consistent with known physical dependencies on assembly history and core baryon physics, and future merger-tree tests can assess these interpretations. The scatter reductions are weaker at $z=0.5$ (14--17\% for Y--M, against 26--31\% at $z=0$), even when the coefficients or the concentration apertures are refitted at that redshift. The uncorrected relations are equally precise at the two snapshots, so the weakening lies in the corrections, which remove about half as much variance at $z=0.5$. This redshift dependence, together with the dependence on feedback and selection, limits the transportability of our calibration. 

We suggest that the gas-concentration-corrected Y--M proxy, $E(z)^{-2/5}Y^\alpha\exp(Cc_{\rm gas})$, is the most promising candidate for validation with resolved SZ and X-ray data, for example from NIKA2 LPSZ and MUSTANG-2 (Section~\ref{sec:observer}). The stellar-to-gas proxy has lower scatter still but needs total stellar masses that include the intracluster light, which wide-area Euclid imaging could provide for many clusters with X-ray gas masses. The next steps toward survey use are to recover these three-dimensional inputs from mock observations, recalibrate the proxies to a program's mass conventions and an external mass scale, compare them with spectroscopic-$Y_X$ and mock-observed hydrostatic masses, and test their transport across simulations and redshift (Section~\ref{sec:future}).

\section*{Acknowledgements}
We gratefully acknowledge the MillenniumTNG team for access to the simulation data \citep{MTNGClusters} and the facilities and staff of the Yale Center for Research Computing.
D.W. gratefully acknowledges the Texas Advanced Computing Center (TACC) at The University of Texas at Austin for providing computational resources under allocations PHY26026 and PHY26029, and the computing staff of the Institute for Advanced Study for their support.
D.W. acknowledges support in the form of complimentary academic subscriptions from OpenAI (ChatGPT for Academic Researchers) and Anthropic (Claude for Scientists).
This work used large language models (LLMs), including Claude Opus~5.5 and Claude Fable~5.2, to assist with literature review, coding, running scripts, documentation, and refining parts of this text; all such use was closely supervised by the authors. The authors take full responsibility for the scientific content, accuracy, and integrity of this paper.

\section*{Data availability}
This work uses the hydrodynamical MillenniumTNG simulation \citep{MTNGClusters}. The MillenniumTNG simulation data are not yet publicly available; information on the project is available at \url{https://www.mtng-project.org}. The per-halo gas-density, pressure and stellar-mass profiles and the cluster catalogue we derived from it are available upon reasonable request to the authors. The analysis code, including the random-forest, symbolic-regression and agent searches, the frozen evaluation, the agent's session logs, and the notebooks that reproduce every figure and table from these data, is available at \url{https://github.com/ChaseE-17/mtng-cluster-mass-proxies}.

\bibliographystyle{mnras}
\bibliography{refs}

\begin{appendix}

\section{Sample selection, hydrostatic baseline, and aperture effects}
\label{app:hse}
\begin{figure}
  \centering
  \includegraphics[width=0.47\textwidth]{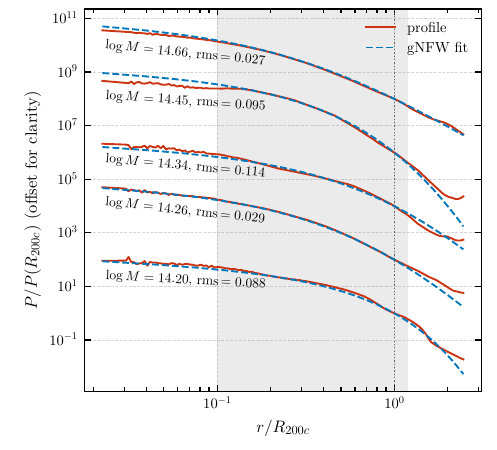}
  \caption{\textbf{Example generalized Navarro--Frenk--White (gNFW) pressure-profile fits.} Thermal pressure profiles of five halos at the 10th, 30th, 50th, 70th, and 90th percentiles of $M_{200c}$ in our sample (solid red) and their respective gNFW fits (dashed blue), each normalized to its own pressure at $R_{200c}$ and offset vertically by a factor of $10^{2}$ for clarity. The shaded gray band is the fit range $0.10$--$1.20\,R_{200c}$ and the dotted line marks $R_{200c}$. Profile labels report the log of halo mass, $\log M\equiv\log_{10}M_{200c}$, and the root-mean-square log residual of the fit.}
  \label{fig:profiles}
\end{figure}

Figure~\ref{fig:profiles} shows example gNFW fits over the catalog-radius window used for sample selection (Section~\ref{sec:data}). To select the sample, we required this fit to converge with a finite, positive hydrostatic mass, an outer slope $\beta_{\rm P}>0.3$, and a root-mean-square log pressure residual below 0.25 over the fitted interval; these criteria removed 23 of the 3453 halos. The hydrostatic baseline instead uses the window around the self-consistent radius $\widehat R_{\rm HSE}$ (Section~\ref{sec:aperture}), which has a median of $0.92\,R_{200c}$ (16th--84th percentiles 0.87--0.97) and is found without true-mass information. The fitted amplitude, $A=1.30$, implies $b\approx0.23$, comparable to the $b_{200}\approx0.2$ of \citet{Gianfagna2023}, and our scatter, $\sigln=0.19$ ($\sigma_b\approx0.15$ in $M_{\rm HSE}/M$), lies within the 0.15--0.21 found at $R_{500c}$ in FLAMINGO \citep{Kay2024}. Within the true $R_{200c}$, the hydrostatic scatter falls to 0.123: the uncorrected Y--M, uncorrected gas-mass, and hydrostatic scatters are smaller by factors of 1.13, 1.40, and 1.54 than within the estimated radii (Table~\ref{tab:true-radius}; Section~\ref{sec:radius-disc}). These drops follow from feedback between an estimate and its aperture. A halo whose observable $X$ scatters high at fixed mass receives a higher estimated mass and hence a larger aperture, $\widehat R\propto\widehat M^{1/3}$, within which $X$ is higher again. If the aperture solver uses $\widehat M\propto X^{\gamma}$ and $X(<r)\propto r^{s}$ near the aperture, this loop multiplies the log scatter by approximately $1/(1-\gamma s/3)$. With $\gamma=3/5$ and 1 (equation~\ref{eq:radius}) and the median slopes at the estimated radius, $s=0.49$ for $Y$ and 0.83 for $M_{\rm gas}$, the factor is 1.11 and 1.38, close to the measured 1.13 and 1.40. The hydrostatic factor implies $s\approx1.05$, as expected for a mass profile that grows nearly in proportion to radius, and the feedback accounts for $1-(0.123/0.190)^2=58$\% of the hydrostatic variance. Because the hydrostatic baseline and the proxies use the same profiles, their errors are correlated.

\begin{table}
\centering
\caption{\textbf{Effect of the measurement aperture on the evaluation scatter.} Log scatter $\sigln$ on the 688 evaluation halos, with the inputs measured within each estimator's own estimated radius ($\widehat R_{\rm ref}$ or $\widehat R_{\rm HSE}$, as in Table~\ref{tab:evaluation}) and within the true $R_{200c}$. The analytic forms have a free slope and the hydrostatic mass a free amplitude. Every scatter is lower within the true radius, and the hydrostatic scatter falls most, from 0.190 to 0.123.}
\label{tab:true-radius}
\begin{tabular}{lrr}
\toprule
Estimator & Estimated radius & True $R_{200c}$\\
\midrule
$M_{\rm HSE}$ & 0.190 & 0.123\\
$E(z)^{-2/5}Y^\alpha$ & 0.076 & 0.067\\
$E(z)^{-2/5}Y^\alpha e^{Cc_{\rm gas}}$ & 0.056 & 0.053\\
$M_{\rm gas}^\beta$ & 0.073 & 0.053\\
$M_{\rm gas}^\beta c_{\rm gas}^p$ & 0.067 & 0.050\\
$M_{\rm gas}^\beta (M_\star/M_{\rm gas})^{S}$ & 0.053 & 0.040\\
\bottomrule
\end{tabular}
\end{table}

\section{Self-similar-slope calibrations}
\label{app:fixed}
During the search, we held the slopes at their self-similar values, $\alpha=3/5$ and $\beta=1$ (Section~\ref{sec:final}). Table~\ref{tab:fixed-slope} gives the constants and evaluation statistics of each analytic form calibrated with these fixed slopes, in the conventions of Tables~\ref{tab:coefficients} and \ref{tab:evaluation}. Fixing the slope raises the scatter most for the uncorrected gas-mass relation, from 0.0734 to 0.0824, and least for the stellar-to-gas form, from 0.0533 to 0.0534 (Section~\ref{sec:prescriptions}).

\begin{table*}
\centering
\caption{\textbf{Analytic proxies calibrated with self-similar slopes.} Same as Tables~\ref{tab:coefficients} and \ref{tab:evaluation}, but with the slope fixed at $\alpha=3/5$ or $\beta=1$. Coefficient uncertainties are 16th--84th percentile half-widths from 4000 bootstrap refits of the training set, and scatter intervals are as in Table~\ref{tab:evaluation}. Fixing the slope raises the Y--M scatters by at most 0.002 and the gas-mass scatters by up to 0.009, most for the uncorrected relation, and leaves the stellar-to-gas scatter unchanged.}
\label{tab:fixed-slope}
\small\setlength{\tabcolsep}{3pt}
\begin{tabular}{lrrrr}
\toprule
Estimator form, $\widehat M\propto\ldots$ & $a$ & Coefficient & $\sigma_{\ln}$ & $b_{\ln}$\\
\midrule
$E(z)^{-2/5}Y^{3/5}$ & $2.743\pm0.004$ & --- & $0.0764^{+0.0021}_{-0.0023}$ & $+0.0004$\\
$E(z)^{-2/5}Y^{3/5}e^{Bc_Y}$ & $3.89\pm0.03$ & $B=-0.608\pm0.014$ & $0.0599^{+0.0021}_{-0.0023}$ & $+0.0012$\\
$E(z)^{-2/5}Y^{3/5}e^{Cc_{\rm gas}}$ & $4.01\pm0.03$ & $C=-0.831\pm0.018$ & $0.0581^{+0.0022}_{-0.0024}$ & $+0.0019$\\
\midrule
$M_{\rm gas}$ & $0.7300\pm0.0011$ & --- & $0.0824^{+0.0031}_{-0.0033}$ & $-0.0030$\\
$M_{\rm gas}c_{\rm gas}^p$ & $0.571\pm0.004$ & $p=-0.308\pm0.009$ & $0.0699^{+0.0038}_{-0.0041}$ & $-0.0015$\\
$M_{\rm gas}e^{DM_\star/Y_{X,\mathrm{mw}}}$ & $0.626\pm0.002$ & $D=2.54\pm0.06$\,keV & $0.0624^{+0.0037}_{-0.0041}$ & $-0.0026$\\
$M_{\rm gas}(M_\star/M_{\rm gas})^{S}$ & $1.623\pm0.025$ & $S=0.347\pm0.006$ & $0.0534^{+0.0030}_{-0.0033}$ & $-0.0013$\\
\bottomrule
\end{tabular}
\end{table*}

\section{Alternative forms of the stellar-to-gas correction}
\label{app:forms}
Section~\ref{sec:final} replaces the selected stellar-to-thermal term with the power law $(M_\star/M_{\rm gas})^{S}$. We compared this power law with two other forms of the same complexity in $M_\star/M_{\rm gas}$: the exponential $\exp(SM_\star/M_{\rm gas})$ and the baryon-mass form $(M_{\rm gas}+\kappa M_\star)^{\beta}$. The three forms give comparable scatters: 0.0501, 0.0504, and 0.0502 in cross-validation, and 0.0533, 0.0535, and 0.0533 on the evaluation set. The baryon-mass form needs a weight $\kappa\approx5$; the plain sum, $\kappa=1$, gives 0.0667. We deliver the power law because, unlike the other two forms, its exponent does not change when every stellar mass is rescaled by a constant factor (Section~\ref{sec:final}).

\section{Information screen across observational regimes}
\label{app:screen}
This appendix gives the full information screen summarized in Section~\ref{sec:feature-importance}.

\begin{figure}
\centering
\includegraphics[width=0.47\textwidth]{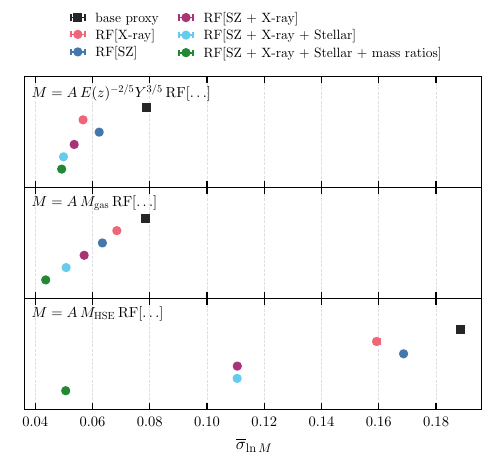}
\caption{\textbf{Information screen across observational regimes.} Each row shows a fixed-slope base proxy (black square) and its RF corrections with five feature sets, each without the base's own observable. The first two sets, X-ray and SZ, are alternatives; the next three add, in turn, the remaining SZ + X-ray features, the stellar mass, and the mass ratios (Appendix~\ref{app:screen}). Points show the CV scatter from 5$\times$5 CV on the 2742 training halos, and horizontal bars, mostly smaller than the points, show its standard deviation over the five repeats. Adding features lowers the Y--M and gas-mass scatters from about 0.079 to 0.044--0.050, whereas the hydrostatic scatter falls only to about 0.11 until the mass ratios are added. The low scatter of that last point arises because the RF can rebuild $M_{\rm gas}$ from $M_{\rm HSE}$ and $f_{\rm gas,HSE}$, rather than correct the hydrostatic mass.}
\label{fig:screen}
\end{figure}

The information screen probes how much information each available observational regime can add to a base under a common flexible RF treatment. Figure~\ref{fig:screen} compares the fixed-slope SZ, gas-mass, and hydrostatic bases under their RF corrections at proxy-defined apertures, using the shared 5$\times$5 CV. The models use the broad feature sets of Section~\ref{sec:features}: the X-ray pool $\{M_{\rm gas},c_{\rm gas}\}$, the SZ pool $\{Y,c_Y\}$, a joint SZ + X-ray pool that adds $\{M_{\rm HSE},c_{\rm HSE},kT(R),Y_{X,\mathrm{mw}}\}$ to their union, a joint SZ + X-ray + Stellar pool that adds $M_\star$, and a final SZ + X-ray + Stellar + mass ratios pool that adds $\{M_\star/M_{\rm gas},f_{\rm gas,HSE}\}$. X-ray and SZ sets are alternatives, while the subsequent sets provide nested additions to their joint pool. Each base drops its own direct observable. 

The CV scatters of the uncorrected relations are 0.0789 for Y--M, 0.0785 for gas mass, and 0.1885 for the hydrostatic mass. The richer feature pools improve all bases to differing degrees. For Y--M, the broad X-ray pool gives 0.0567 versus 0.0623 for the SZ pool, and their joint pool gives 0.0536. For gas mass, the corresponding values are 0.0685, 0.0634, and 0.0571. Adding stellar information gives 0.0499 and 0.0508 for Y--M and gas mass, respectively.  These scatter reductions demonstrate useful information across these observational regimes. By contrast, the hydrostatic correction lags behind, with joint SZ + X-ray and the additional stellar pool both at 0.1105.

Note that this screen differs from the base-specific structural search in that we additionally probe how the addition of mass ratios to the final SZ + X-ray + Stellar set affects mass prediction. Adding these mass ratios to the gas-mass and hydrostatic pools can effectively reconstruct or replace the base through algebraic combinations. For example, $M_{\rm gas}=f_{\rm gas,HSE}M_{\rm HSE}$, and the richest hydrostatic RF pool can therefore exploit the lower-scatter gas-mass information rather than simply correct the hydrostatic mass. Its resulting scatter is 0.0506, comparable to that of the SZ + X-ray + stellar-augmented gas-mass proxy. This directly motivates the denominator exclusions imposed when curating correction inputs (Section~\ref{sec:features}). The screen motivates the Y--M and gas-mass relations as targets for the compact equation search; we do not search for compact corrections to the hydrostatic mass, which instead serves as the baseline in Section~\ref{sec:prescriptions}.

\section{Seed repeatability}
\label{app:seeds}
\begin{figure*}
\centering
\includegraphics[width=.75\textwidth]{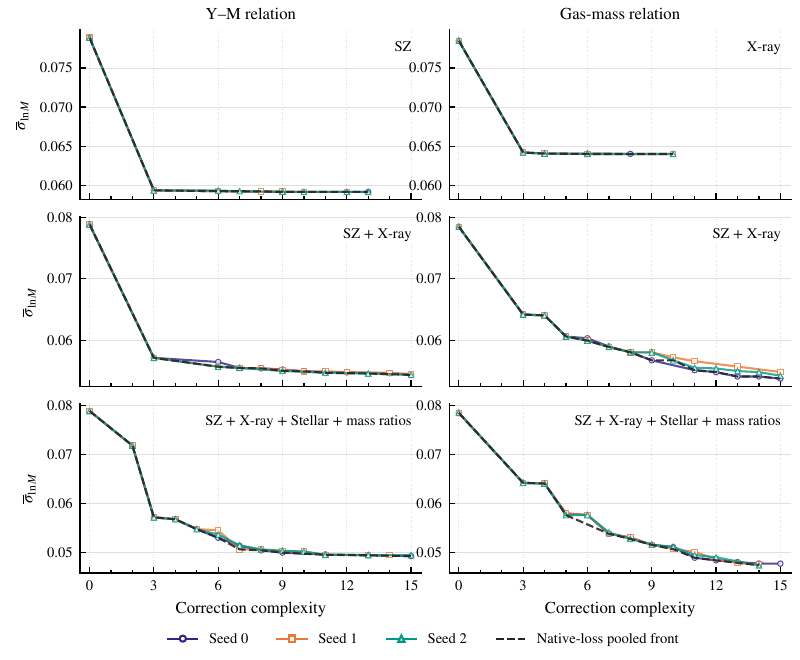}
\caption{\textbf{PySR scatter--complexity fronts for each of three random seeds.} Columns show the Y--M and gas-mass relations, and rows show the observational regimes of Fig.~\ref{fig:front-regimes} (SZ alone for Y--M and X-ray alone for gas mass in the top row). We score the front of each seed with the common fixed-slope 5$\times$5 CV. The dashed black line is the front pooled over the three seeds, with candidates chosen by PySR's own search loss before rescoring. The three seeds give nearly identical fronts, and all three find the same complexity-3 corrections.}
\label{fig:seeds}
\end{figure*}

Since PySR is a stochastic search, we ran PySR with three seeds. Figure~\ref{fig:seeds} shows the scatter-complexity fronts across each of the three seeds. The concentration correction functions are discovered across all seeds in the SZ + X-ray regimes. For the gas-mass relation and the broadest observational regime, the selected stellar-to-thermal exponential correction appears in one seed, while the same stellar-to-thermal ratio appears in the other two seeds as an affine correction with slightly higher scatter. The selected corrections are therefore reproducible across seeds.

\section{LLM-agent discovery provenance}
\label{app:agent}

For transparent reporting of our LLM-agent run, Table~\ref{tab:agent-run} records the model, access, budgets, and stopping rules. Note that the agent was allowed, but not instructed, to search the web, and it made no web searches or fetches in either run. A prompt that directs the agent to the literature might make more use of this access, but we did not test one.

The scorer checks that each submitted expression is of admissible form, fits its constants within each training fold, scores it with the shared 5$\times$5 CV, compares it with the accepted front, and records feedback for the next session. For a candidate expression (cand) and an accepted expression (acc), let $d_k=\sigma_{{\rm acc},k}-\sigma_{{\rm cand},k}$, where $k$ indexes the 25 cross-validation fits. The implemented statistic is
\begin{equation}
t_{\rm corr}=\frac{\overline d}{\sqrt{(1/25+n_{\rm va}/n_{\rm tr})\,s_d^2}},
\end{equation}
where $s_d^2$ is the sample variance of $d_k$ over the 25 fits and $n_{\rm va}/n_{\rm tr}=1/4$ is the ratio of validation to training set sizes. Because the 25 fits share most of their training halos, the $d_k$ are correlated, and the naive standard error, $s_d/\sqrt{25}$, would be too small; the added $n_{\rm va}/n_{\rm tr}$ term is the approximate correction of \citet{NadeauBengio2003} for this correlation. A candidate enters the accepted set only if $t_{\rm corr}>2.33$ \citep{NadeauBengio2003,BouckaertFrank2004} against every accepted expression of equal or lower complexity. This one-sided threshold corresponds to a 1\% false-acceptance rate for a normal statistic. We chose this level, stricter than the common 5\% ($t_{\rm corr}>1.64$), because each run tests many candidates, each against several accepted expressions, so false acceptances would otherwise accumulate over a run. Note that acceptance depends on the order in which candidates were proposed, so the accepted front is path-dependent; the final selection on the union of the rescored agent and PySR fronts reduces this dependence (Section~\ref{sec:agent}).

We also set a stopping rule, never reached, that would have stopped a run after 30 consecutive sessions without a change to the accepted front. We chose this number as a rough guide from the `rule of three' \citep{Hanley1983}: if the sessions were independent, 30 sessions without a change would suggest that the chance of a further session changing the front is below about 10\%.

\begin{table}
\centering
\caption{\textbf{Configuration of the large language model (LLM) agent equation search.} The model name is the identifier the run recorded. The recorded costs apply to these runs at the pricing of the time; they are neither a forecast nor a resource-matched comparison with PySR.}
\label{tab:agent-run}
\small
\begin{tabular}{@{}lp{0.66\columnwidth}@{}}
\toprule
Item & Recorded configuration \\
\midrule
Model & \texttt{claude-opus-5-5} \\
Replications & One run per base relation (joint feature set) \\
Inputs & Reduced base-specific feature sets (Table~\ref{tab:features}), current equation scatter-complexity front, and scoring feedback \\
Tools & Public web search/fetch and sandboxed Python; no evaluation-data access \\
Web use & Allowed, but no web searches or fetches used in either run \\
Generation settings & No explicit temperature or provider seed recorded \\
Session budget & At most 900 s and US\$1 per session \\
Stop rules & At most 80 sessions or 30 sessions without front movement \\
Actual stop & 80-session cap for both base relations \\
Recorded cost & Y--M: US\$53.88; gas-mass: US\$50.80 \\
\bottomrule
\end{tabular}
\end{table}

\section{Concentration aperture sensitivity}
\label{app:aperture}

Cluster profile observations have radius-dependent scatter. For example, X-COP observations report higher variations at halo cores and outskirts \citep{Ghirardini2019XCOP}. Thus, the inner/outer aperture pair that defines our concentration features might not be the most informative pairing when observation scatter is considered. Furthermore, our assumed aperture pair $(R/2,R)$ might not be the most informative pairing within the correction term for each base relation. 

\begin{figure*}
\centering
\includegraphics[width=.99\textwidth]{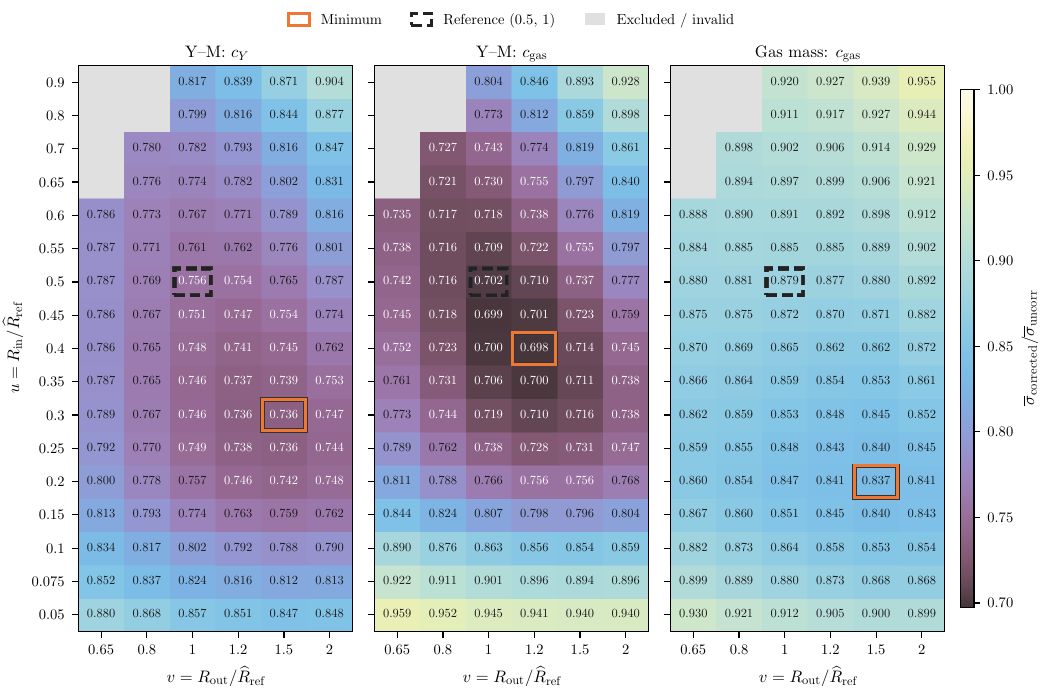}
\caption{\textbf{Sensitivity of the concentration corrections to the inner and outer concentration apertures.} Each panel shows one concentration-corrected proxy. The inner and outer radii of the concentration are $u$ and $v$ times the proxy-defined radius $\widehat R_{\rm ref}$, while the base observable stays at $\widehat R_{\rm ref}$. Cells give the ratio of the corrected to the uncorrected CV scatter from 5$\times$5 CV on the 2742 training halos. Orange outlines mark the grid minimum and dashed black outlines the standard pair, $(u,v)=(0.5,1.0)$; gray cells have $u\geq v$, no valid fit, or insufficient profile coverage. The best pairs lower the scatter ratio by at most 0.04 relative to the standard pair, but all three use outer radii beyond $\widehat R_{\rm ref}$, which are harder to measure.}
\label{fig:aperture}
\end{figure*}

Define
\begin{equation}
c_X(u,v)=\frac{X(<u\widehat R_{\rm ref})}{X(<v\widehat R_{\rm ref})},
\quad u=\frac{R_{\rm in}}{\widehat R_{\rm ref}},\quad
v=\frac{R_{\rm out}}{\widehat R_{\rm ref}},
\end{equation}
for $X=Y$ or $M_{\rm gas}$. We construct a grid of values for $u$ and $v$. Each valid pair is run on all training halos with the shared 5$\times$5 CV and fold-specific aperture calibration, and each proxy refits its coefficients and slope in each training fold. Figure~\ref{fig:aperture} displays the ratio of the CV scatters. 

The grid minima are $(0.3,1.5)$ for the $c_Y$ corrected Y--M equation, $(0.4,1.2)$ for the $c_{\rm gas}$ corrected Y--M equation, and $(0.2,1.5)$ for the $c_{\rm gas}$ corrected gas-mass equation. Their CV scatters are 0.0577, 0.0547, and 0.0582, compared with 0.0593, 0.0550, and 0.0611 at the standard $(0.5,1.0)$ pair. All five repeats identify the same minima. Appendix~\ref{app:redshift} repeats the scan for each snapshot separately.

Scatter reductions correspond to higher contrast between the inner and outer apertures. For gas concentration, this contrast changes the balance between central structure and the outer reservoir. However, measuring it requires both angular resolution at the inner radius and low-surface-brightness sensitivity at the outer one. X-COP's median density and SZ-pressure coverage reaches $1.8R_{500c}$ and $2.3R_{500c}$, compared with $0.9R_{500c}$ for spectroscopic temperature \citep{Ettori2019XCOP}. This unfortunately does not demonstrate routine coverage to $1.5R_{200c}$. CHEX-MATE generally targets thermodynamics to $R_{500c}$, and interferometric SZ observations require control of missing large-scale flux \citep{CHEXMATE2021,Rossetti2024CHEXMATE,Kitayama2016ALMA}. On the other hand, AtLAST's proposed wide-field dynamic range motivates possible future measurements for high-contrast aperture pairs \citep{DiMascolo2025AtLAST}.

We retained the standard $(0.5,1.0)$ pair at $\widehat R_{\rm ref}\approx R_{200c}$, which follows \citet{jaySR} and is a simulation convention rather than a choice optimized for observations. With the outer radius restricted to $0.65\widehat R_{\rm ref}$, close to $R_{500c}$, the best pairs give scatter ratios of 0.735 and 0.786 for the $c_{\rm gas}$- and $c_Y$-corrected Y--M relations and 0.859 for the $c_{\rm gas}$-corrected gas-mass relation, compared with 0.702, 0.756, and 0.879 for the standard pair. With this outer radius, the best Y--M pair is $(0.60,0.65)$, which is closer to a slope at $R_{500c}\approx0.65R_{200c}$ than to an inner-to-outer contrast (Section~\ref{sec:observer}). Further validations on observational data should consider the trade-off between observational feasibility and feature information.

\section{Kernel-width sensitivity and supporting halos}
\label{app:width}
\begin{figure*}
\centering
\includegraphics[width=.75\textwidth]{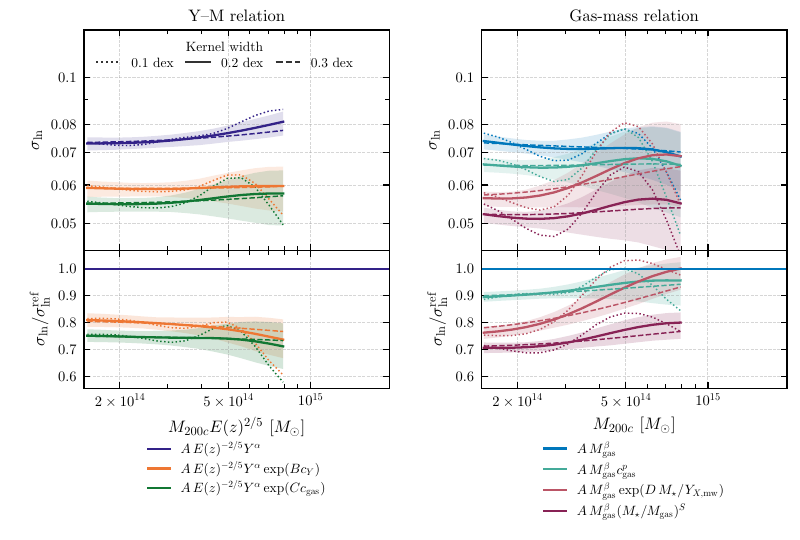}
\caption{\textbf{Sensitivity of the scatter curves to the Gaussian kernel width of the Kernel-Localized Linear Regression (KLLR).} Left: Y--M proxies over $M_{200c}E(z)^{2/5}$; right: gas-mass proxies over $M_{200c}$, as in Figs~\ref{fig:scatter-y} and \ref{fig:scatter-gas}. Top panels show the log scatter, and bottom panels its ratio to that of the uncorrected relation. Dotted, solid, and dashed lines use widths of 0.1, 0.2 (fiducial), and 0.3 dex; colored bands are paired pointwise 16th--84th percentile intervals from 1000 snapshot-stratified bootstrap draws, shown for 0.2 dex only. The 0.2 and 0.3 dex curves agree within the bands, whereas the 0.1 dex curves fluctuate at the high-mass end, where few halos contribute.}
\label{fig:width}
\end{figure*}

Figure~\ref{fig:width} varies the KLLR Gaussian width between 0.1, 0.2, and 0.3~dex without changing center locations or shared bootstrap draws. Only the fiducial 0.2-dex bands are shown. The Y--M relation uses the scaled mass coordinate, matching its main stacked figure, while the gas-mass relation uses the physical mass coordinate. This checks how smoothing affects apparent local structure.

Most of the largest differences for the Y--M relation occur near the one-sided upper boundary. The gas-mass relation shows more sensitivity across the mass population, particularly for the two stellar corrections. The Y--M proxies keep the same local scatter ordering, whereas the gas-mass proxies change local scatter ordering across the tested Gaussian widths, particularly at higher masses.

One halo at $z=0.5$ contributes prominently to a binned-scatter maximum near $5\times10^{14}\,{\rm M}_\odot$. We retained this halo in all kernels, and KLLR smoothing distributes its influence.

\section{Snapshot dependence}
\label{app:redshift}

To assess redshift dependence, we define
\begin{equation}
\Delta_z\langle\ell\rangle(M)=\langle\ell\mid M,z=0.5\rangle-
\langle\ell\mid M,z=0\rangle.
\end{equation}
We independently resample each snapshot, with draws shared across the mass proxies. The mean offsets of the Y--M proxies are $-0.0218\pm0.0062$ (uncorrected), $-0.0293\pm0.0055$ (pressure-concentration-corrected), and $-0.0245\pm0.0053$ (gas-concentration-corrected). These proxies predict roughly 2--3\% lower mass at $z=0.5$ after applying the self-similar prefactor, and the corrections do not remove this normalization difference. The mean offsets of the gas-mass proxies are $+0.0154\pm0.0068$ (uncorrected), $+0.0088\pm0.0070$ (gas-concentration-corrected), $-0.0110\pm0.0066$ (stellar-to-thermal), and $+0.0193\pm0.0056$ (stellar-to-gas).

\begin{table*}
\centering
\caption{\textbf{Redshift dependence of the proxies.} The mean offset is the KLLR mean log residual at $z=0.5$ minus that at $z=0$, over a common physical-mass coordinate, with its bootstrap standard deviation. Scatter ratios divide the scatter of each free-slope correction by that of its uncorrected relation on the evaluation halos of one snapshot. We calibrate the forms on both snapshots or, in the last column, on the $z=0.5$ training halos alone. Every correction reduces the scatter less at $z=0.5$, and refitting at $z=0.5$ changes the ratios by at most 0.026.}
\label{tab:snapshot}
\begin{tabular}{lrrrr}
\toprule
Estimator form & Mean offset & Ratio $z=0$ & Ratio $z=0.5$ & Ratio $z=0.5$, $z=0.5$ fit \\
\midrule
$E(z)^{-2/5}Y^\alpha$ & $-0.0218\pm0.0062$ & 1.000 & 1.000 & 1.000 \\
$E(z)^{-2/5}Y^\alpha e^{Bc_Y}$ & $-0.0293\pm0.0055$ & 0.737 & 0.863 & 0.859 \\
$E(z)^{-2/5}Y^\alpha e^{Cc_{\rm gas}}$ & $-0.0245\pm0.0053$ & 0.689 & 0.833 & 0.836 \\
$M_{\rm gas}^\beta$ & $+0.0154\pm0.0068$ & 1.000 & 1.000 & 1.000 \\
$M_{\rm gas}^\beta c_{\rm gas}^p$ & $+0.0088\pm0.0070$ & 0.855 & 1.024 & 0.998 \\
$M_{\rm gas}^\beta e^{DM_\star/Y_{X,\mathrm{mw}}}$ & $-0.0110\pm0.0066$ & 0.775 & 0.936 & 0.929 \\
$M_{\rm gas}^\beta (M_\star/M_{\rm gas})^{S}$ & $+0.0193\pm0.0056$ & 0.665 & 0.820 & 0.818 \\
\bottomrule
\end{tabular}
\end{table*}

\begin{figure*}
\centering
\includegraphics[width=.75\textwidth]{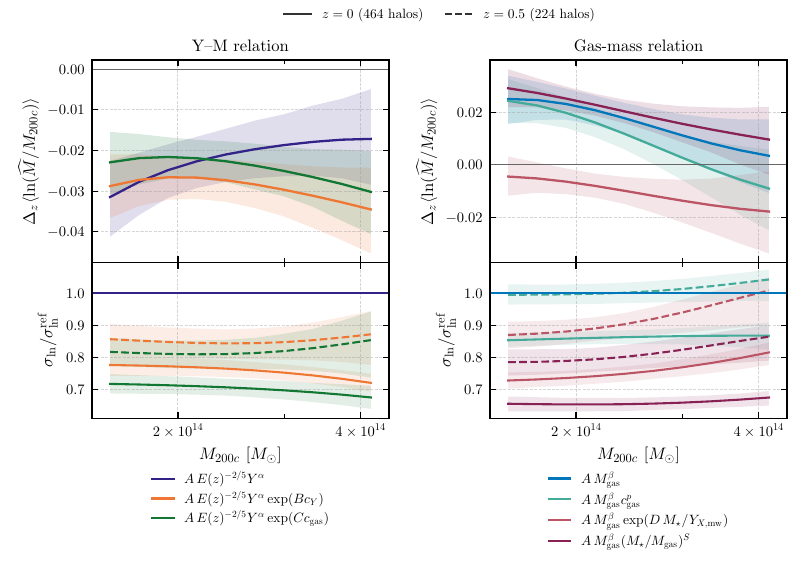}
\caption{\textbf{Redshift dependence of the analytic proxies as a function of true mass.} Top: KLLR mean log residual at $z=0.5$ minus that at $z=0$ for each analytic proxy calibrated on the training set. Bottom: scatter of each correction relative to its uncorrected relation at $z=0$ (solid; 464 evaluation halos) and $z=0.5$ (dashed; 224 evaluation halos). Colored envelopes are pointwise 16th--84th percentile intervals from 1000 bootstrap draws, resampled independently in each snapshot. Each snapshot has its own kernel centers, so the $z=0.5$ curves end at lower mass. The mean residuals of the two snapshots differ by at most about 0.035, and every correction reduces the scatter less at $z=0.5$; the $c_{\rm gas}$-corrected gas-mass proxy gives no reduction there (Table~\ref{tab:snapshot}).}
\label{fig:redshift}
\end{figure*}

Figure~\ref{fig:redshift} depicts the correction gains over true mass, per snapshot. The correction gains are weaker at $z=0.5$ (Table~\ref{tab:snapshot}). In particular, the gas-concentration-corrected gas-mass estimator has no aggregate scatter advantage at $z=0.5$. Refitting each form on the training halos of a single snapshot, with the aperture held fixed, changes the $z=0.5$ scatter ratios by at most 0.03, from 0.833 to 0.836 for the gas-concentration-corrected Y--M relation and from 1.024 to 0.998 for the gas-concentration-corrected gas-mass relation. The Y--M concentration coefficients $B$ and $C$ change by less than 10\% between the two snapshots. Reweighting the $z=0$ evaluation halos to the $z=0.5$ mass distribution changes the $z=0$ ratios by less than 0.02. The weaker gains are therefore not caused by the dominance of $z=0$ halos in the training set or by the different mass coverage of the snapshots. Nor are they caused by noisier base relations: the uncorrected scatters are 0.076 and 0.074 for Y--M and 0.073 and 0.072 for gas mass at $z=0$ and 0.5. The outer gas profiles and the non-thermal pressure fraction scale with the mean density, not the critical density \citep{Nelson14b,Lau2015}, so $R_{200c}$ lies further out in units of $R_{200m}$ at $z=0.5$ ($R_{200c}/R_{200m}\approx0.8$, against 0.6 at $z=0$) and the best apertures might shift. Repeating the aperture scan of Appendix~\ref{app:aperture} with each snapshot fitted and scored separately, the best pairs at $z=0.5$ give scatter ratios of 0.771 and 0.736 for the $c_Y$- and $c_{\rm gas}$-corrected Y--M relations, against 0.778 and 0.739 for the standard pair, so the aperture pair does not explain the weakening of the Y--M corrections. For the $c_{\rm gas}$-corrected gas-mass relation, the best pair at $z=0.5$, $(0.20,0.65)$, gives 0.891 against 0.943. Section~\ref{sec:transport} discusses possible physical causes, which our two snapshots cannot separate. This is a useful qualification for applications to higher-redshift samples and motivates additional snapshots.

\section{Residual feature dependence}
\label{app:dependence}
\begin{figure*}
\centering
\includegraphics[width=.99\textwidth,height=.85\textheight,keepaspectratio]{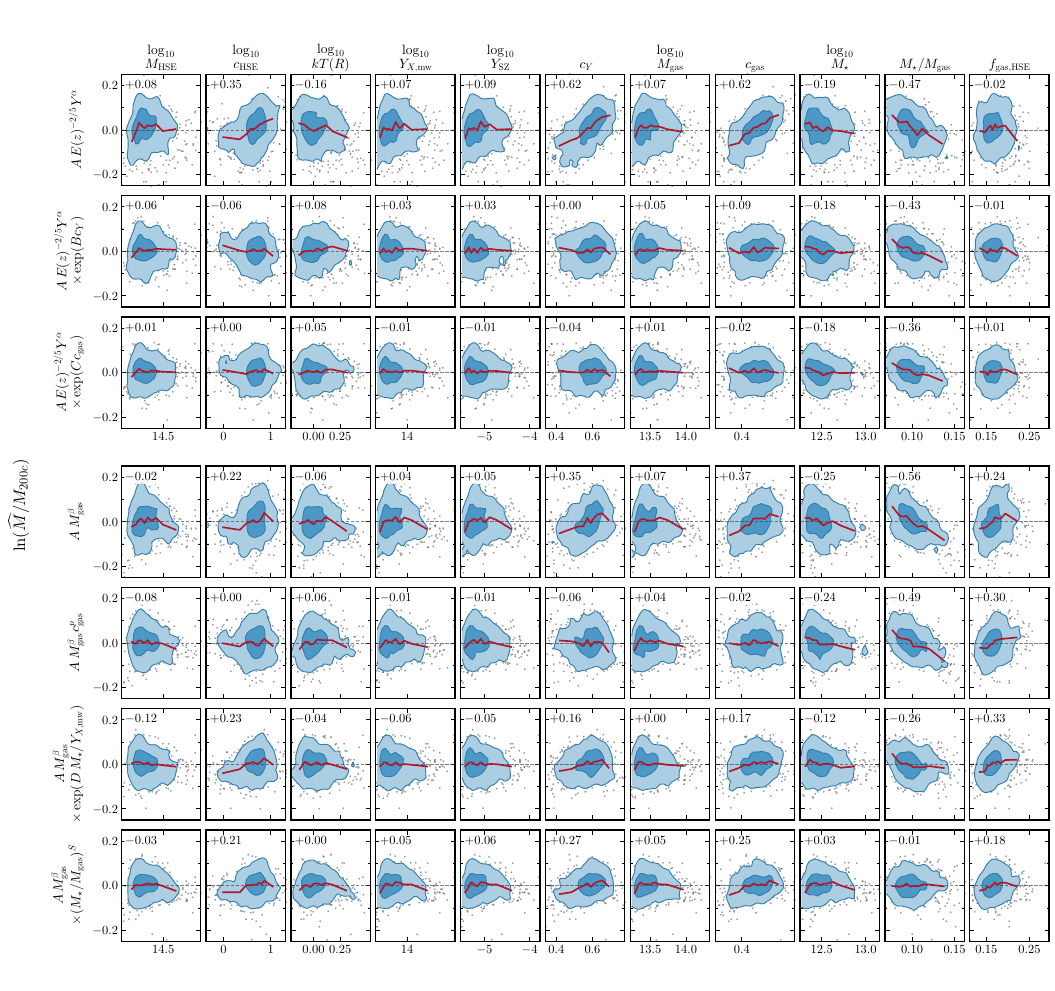}
\caption{\textbf{Residual dependence of each mass proxy on the secondary features, for the 688 evaluation halos.} Rows show the seven proxies: the uncorrected Y--M relation and its two corrections (top three rows), and the uncorrected gas-mass relation and its three corrections (bottom four rows). Columns show the log residual against each feature, measured within the proxy-defined aperture of the relation, with logarithmic feature axes where labeled. Blue contours enclose about 39 and 86\% of the smoothed point density, red lines are running medians, and numbers give the Spearman rank correlation. Each concentration correction removes the concentration trend of its uncorrected relation, whereas a trend with $M_\star/M_{\rm gas}$ remains for every proxy except the stellar-to-gas correction.}
\label{fig:dependence}
\end{figure*}

Figure~\ref{fig:dependence} shows the final evaluation residuals against measured features at each relation's proxy-defined aperture. The seven rows contain both uncorrected relations and all five corrected equations.

Each concentration correction removed the dominant concentration trend, whereas the two stellar corrections reduce it only partly. Noticeably, the $M_\star/\Mgas$ trend remains for each analytic prediction except the stellar-to-gas correction. Remaining correlations represent potentially unused information.

\end{appendix}

\end{document}